\documentclass[aps,prl,reprint,nofootinbib,amsmath,amssymb]{revtex4-2}

\usepackage{graphicx}
\usepackage{bm}
\usepackage[colorlinks=true,citecolor=blue,linkcolor=blue,urlcolor=blue]{hyperref}

\begin{document}
\brokenpenalty=10000

\title{The Vacuum Violates Holographic Entropy Inequalities}

\author{Houssam Ennoura}
\affiliation{Department of Physics and Astronomy, Texas A\&M University, College Station, Texas 77843, USA}

\begin{abstract}
Evidence had suggested that all static holographic entropy inequalities hold at unequal times. They do not, even in the vacuum dual to empty anti--de Sitter space in four or more bulk dimensions. One such inequality, for five boundary regions, bounds a correlation by the sum of three others. In the vacuum all four can take any positive values independently. The violation comes from the shear of bulk light rays, which enters the correlation through its square. The holographic entropy cone at unequal times is therefore strictly larger than the static one.
\end{abstract}

\maketitle

In holography, the entanglement entropy of a region in a quantum system is given by the area of a surface in a curved spacetime with one extra dimension, the bulk~\cite{RT06,HRT07}. This geometry forces the entropies to obey inequalities that general quantum states can violate~\cite{HHM13,BNOSSW15}. They are proven for regions at a moment of time symmetry, a single time about which the bulk looks the same forward and backward~\cite{HT07,BNOSSW15,HC19}. Whether they all hold at unequal times has been open~\cite{GH26}, and the evidence suggested that they do~\cite{CD19,GGHH25a,GHH26,GHHS26,CFWX26}. We show that they do not. Some fail even in the vacuum of a theory dual to Einstein gravity in four or more bulk dimensions.

\begin{figure}[t]
\centering
\includegraphics[width=\columnwidth]{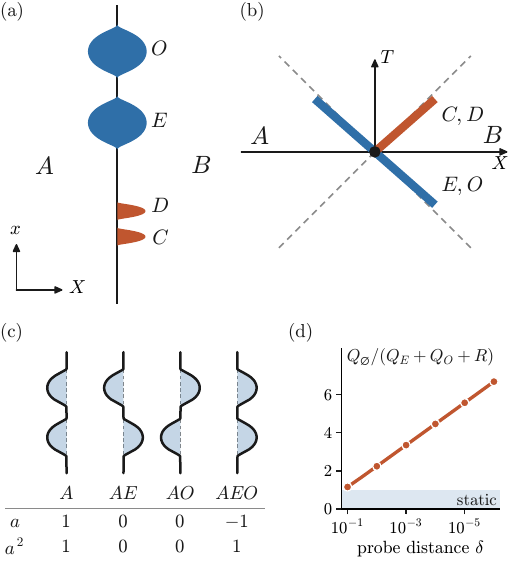}
\caption{(a)~Top view of the boundary in $\mathrm{AdS}_4$ ($p=2$). The probes $C,D$ are close together; the sources $E,O$ straddle $X=0$ (with $A$ stopping at their left ends). (b)~Side view, projected along $x$, showing the nearly null tilts. Dashed lines are light rays. (c)~The edge near the sources for the four conditioning regions. Including a source moves the edge to the right end of that source. The rows give $a$ and $a^2$. (d)~Ratio of the left to the right side of Eq.~\eqref{eq:bound} at order $t^4$. Shading marks the static range. The sources have radius $1/4$ and centers $x=1$ and $1.6$. The probes have radius $\delta/4$ and centers $\pm\delta/2$. Each bump is proportional to $\exp[-1/(1-\xi^2)]$ for $|\xi|<1$ and zero elsewhere, with $\xi$ measured from its center in units of its radius. Panels (a)--(c) are schematic.}
\label{fig:reading}
\end{figure}

Our main example has a simple meaning. Suppose two regions $C$ and $D$ are correlated, given access to a third region $A$. If also having access to $E$ removes that correlation, and having access to $O$ instead removes it too, then $E$ and $O$ must be correlated with each other, given $A$. In the vacuum, we find regions for which $E$ and $O$ each remove the correlation, yet share none themselves, to leading order.

The region $A$ is large, $C$ and $D$ are small and close together at its edge, and $E$ and $O$ lie farther along the same edge (Fig.~\ref{fig:reading}). In terms of conditional mutual informations, where $I(C{:}D\mid A)$ measures the correlation between $C$ and $D$ given $A$, the inequality is
\begin{equation}
\begin{aligned}
I(C{:}D\mid A)\le{}& I(C{:}D\mid AE)+I(C{:}D\mid AO)\\
&+I(E{:}O\mid A).
\end{aligned}
\label{eq:bound}
\end{equation}
To leading order, the correlation between $C$ and $D$ given $A$, $AE$, or $AO$ is proportional to $a^2$, where $a$ depends linearly on the displacement of that region's edge near $E$ and $O$. We choose the regions so that $a=1$ for $A$. Adding $E$ or $O$ moves the edge there and lowers $a$ by one, so $a=0$ for $AE$ and $AO$, while the last term is negligible. At this order the inequality demands $1\le 0+0$. Smaller terms keep the right side from vanishing exactly.

No finite factor can repair the inequality: the ratio of its two sides grows without limit as $C$ and $D$ approach each other. By adjusting the regions, we can give all four correlations any positive values independently. The square comes from the shear of light rays in the bulk. With a common radial cutoff, the same mechanism violates infinitely many independent inequalities.

The proofs at a moment of time symmetry rely on the Ryu--Takayanagi (RT) prescription, in which the entropies are areas of minimal surfaces in one spatial geometry~\cite{RT06}. These surfaces can be cut where they cross and reassembled into trial surfaces for other regions~\cite{HT07,BNOSSW15}. The resulting inequalities define the static entropy cone, the set of all entropies they allow~\cite{BNOSSW15,HC19}. Equivalently, the entropies are minimum cuts on a graph with nonnegative edge weights. At general times, the Hubeny--Rangamani--Takayanagi (HRT) prescription uses extremal surfaces in spacetime instead~\cite{HRT07}. These need not lie on a common slice, so the cut-and-paste argument no longer applies. Strong subadditivity and monogamy of mutual information still hold under the usual hypotheses of the maximin construction (minimizing area on a slice, then maximizing over slices), which include null convergence~\cite{HHM13,Wall14}. Monogamy and subadditivity, applied to the regions and their complement, give every inequality for up to four regions~\cite{BNOSSW15,HC19}. New ones first appear at five regions, where the maximin method has limited reach~\cite{RW18}, and that is where we find the violation. In four or more bulk dimensions, the cone of HRT entropies is therefore strictly larger than the static one, and under the same hypotheses the two first differ at five regions.

The violation occurs in empty anti--de Sitter (AdS) space in every bulk dimension $p+2$ with $p\ge 2$, where $p$ is the number of boundary spatial dimensions. Our regions lie on a single smooth, strictly spacelike Cauchy slice of one boundary, tilted in time, and we work at classical order in Einstein gravity.

\emph{The static bound.---}Let $A,C,D,E,O$ be five boundary regions with disjoint interiors and $B$ their complement. Write $S_K$ for the entropy of $K$ in units of $L^p/(4G_N)$, with $L$ the AdS radius and $G_N$ Newton's constant, and denote unions by juxtaposition. The conditional mutual information,
\begin{equation}
I(C{:}D\mid K)=S_{KC}+S_{KD}-S_K-S_{KCD},
\label{eq:cmi}
\end{equation}
quantifies the correlation between $C$ and $D$ given access to $K$ and is nonnegative by strong subadditivity. We track four such correlations:
\begin{equation*}
\begin{aligned}
Q_\varnothing&=I(C{:}D\mid A),& Q_E&=I(C{:}D\mid AE),\\
Q_O&=I(C{:}D\mid AO),& R&=I(E{:}O\mid A).
\end{aligned}
\end{equation*}
In this notation Eq.~\eqref{eq:bound} is $Q_\varnothing\le Q_E+Q_O+R$. The RT prescription enforces it for regions at a moment of time symmetry. It is Ingleton's inequality~\cite{Ingleton71} for the set function $K\mapsto S_{AK}-S_A$; the Supplemental Material~\cite{SM} gives a short cut-and-paste proof. Bao and Ferko~\cite{BF26} used Eq.~\eqref{eq:bound} to bound the growth of correlations along renormalization group flows, assuming that it holds for the regulated HRT entropies.

\emph{Probes and sources.---}In a flat patch of the boundary with time $T$, longitudinal coordinate $X$, and transverse coordinates $x\in\mathbb{R}^{p-1}$, start from the plane $X=T=0$. Pick smooth, nonnegative, nonzero bump functions $f_i(x)$ ($i\in\{C,D\}$) and $f_j(x)$ ($j\in\{E,O\}$) supported in four disjoint balls, and define lens-shaped regions
\begin{equation}
\begin{aligned}
\text{probe } i:\quad &0<X<\tfrac{t}{2}f_i(x), & T&=\beta X,\\
\text{source } j:\quad &|X|<\tfrac{t}{4}f_j(x), & T&=-\beta X,
\end{aligned}
\label{eq:lenses}
\end{equation}
with tilt $0<\beta<1$ and small width parameter $t>0$ (Fig.~\ref{fig:reading}). The remainder of the half-space $X<0$ is $A$, and that of $X>0$ is $B$; shared faces are glued in unions. For small $t$, a single smooth spacelike Cauchy slice contains all regions, and every region entering Eq.~\eqref{eq:bound} has a smooth edge~\cite{SM}. Each probe profile has unit integral, $\int f_i(x)\,d^{p-1}x=1$, and lies within a distance $\delta$ of $x=0$, while the sources stay at fixed positions away from $x=0$.

We make the slice nearly null by setting $1-\beta=t^4$. In null coordinates $u=T+X$ and $v=T-X$, the edges then differ little from their $\beta=1$ limits. At $\beta=1$, the edge of $AS$ ($S\subseteq\{E,O\}$) sits at $u=0$ and $v=tV_S(x)$, where $V_S=\frac{1}{2}(\pm f_E\pm f_O)$ carries a plus sign for each source outside $S$ and a minus sign for each source in $S$. Adding probe $i$ shifts the edge to $u=tf_i(x)$ on the support of $f_i$.

\emph{One probe reads $a$.---}At $\beta=1$, as the unit-integral probe $C$ shrinks to $x=0$, the coefficient of $t^2$ in the change of entropy when $C$ joins $AS$ tends to
\begin{equation}
a_S=\frac{(p+1)N_p}{2}\int\frac{V_S(x')}{|x'|^{2p}}\,d^{p-1}x',
\label{eq:one}
\end{equation}
where the normalization constant $N_p>0$ is given below Eq.~\eqref{eq:field}. For $\beta<1$, a single probe also changes the local ultraviolet divergence, which cancels in the conditional mutual informations~\cite{SM}. Because Eq.~\eqref{eq:one} is linear in $V_S$, we rescale each source so that replacing $V_S$ by $f_E$ or $f_O$ gives $1$. Then
\begin{equation}
a_\varnothing=1,\qquad a_E=a_O=0,\qquad a_{EO}=-1 .
\label{eq:amp}
\end{equation}
Each source lowers the amplitude by one.

\emph{Two probes read $a^2$.---}For fixed-shape probes rescaled to size $\delta$, the conditional mutual information takes the form
\begin{equation}
I(C{:}D\mid AS)=t^4\big[\kappa_p\,a_S^2\log(1/\delta)+O(1)\big]+O_\delta(t^6),
\label{eq:two}
\end{equation}
where lengths are measured in units of the distance to the sources, $\kappa_p>0$ depends only on $p$ with $\kappa_2=5/(2\pi)$ (End Matter, \emph{Coefficient and ratio}), and the constant in $O_\delta$ may depend on $\delta$. The logarithm is not an ultraviolet divergence; it integrates bulk scales spanning the hierarchy between the probes ($\delta$) and the sources ($1$).

At this order the two sources are uncorrelated. Without probes, all edges entering $R$ lie on the single null plane $u=0$ at $\beta=1$, where all vacuum entropies coincide under a common radial cutoff~\cite{CTT17,CTT18,NSV18}; hence $R=0$ at $\beta=1$ and $R=O(t^6)$ on our slice $1-\beta=t^4$.

Consequently, the logarithm appears on the left side of Eq.~\eqref{eq:bound} and drops out on the right. At order $t^4$, Eq.~\eqref{eq:bound} demands $\kappa_p\log(1/\delta)\le O(1)$, which fails for sufficiently close probes. Moreover,
\begin{equation}
\boxed{\ \lim_{t\to 0}\frac{Q_\varnothing}{Q_E+Q_O+R}\simeq\frac{\kappa_p}{2\lambda}\log\frac{1}{\delta}\qquad(\delta\to 0)\ }
\label{eq:ratio}
\end{equation}
for a finite constant $\lambda>0$ determined by the sources (End Matter, \emph{Coefficient and ratio}). Because the ratio is unbounded as $\delta\to 0$, no finite multiplicative factor on the right side can repair Eq.~\eqref{eq:bound}.

The order of limits is essential: we fix the sources, then choose small $\delta$, and finally take small $t$ with $1-\beta=t^4$. If instead $t\to 0$ at fixed $\beta<1$, quadratic terms of order $(1-\beta^2)t^2$ dominate and Eq.~\eqref{eq:bound} holds. In this construction the boundary slice must become nearly null as the regions become thin.

\emph{Why a square?---}Let $z>0$ be the bulk radial coordinate and set $y=(x,z)$. With $L=1$, the Poincar\'e metric and plane volume form are
\begin{equation}
ds^2=z^{-2}(dy^2-du\,dv),\qquad d\mu=z^{-p}\,d^py .
\label{eq:metric}
\end{equation}
The HRT surfaces for the regions entering Eq.~\eqref{eq:bound} are smooth single-valued surfaces $(u(y),v(y))$ (End Matter, \emph{Which surface is the HRT surface?}). At $\beta=1$ without probes, $u=0$ and $v=tW_S$ solve the exact nonlinear extremal-surface equation via the linear boundary-value problem
\begin{equation}
\begin{gathered}
\Big(\nabla^2-\frac{p}{z}\partial_z\Big)W_S=0,\\
W_S(x,z)=N_p\int\frac{z^{p+1}V_S(x')}{(|x-x'|^2+z^2)^p}\,d^{p-1}x',
\end{gathered}
\label{eq:field}
\end{equation}
where $N_p=\Gamma(p)/[\pi^{(p-1)/2}\Gamma((p+1)/2)]$ normalizes the kernel to unit integral. Adding probe $i$ turns on $u=tF_i$ at leading order, with $F_i$ the same linear extension of $f_i$. Expressed in terms of flat Euclidean gradients $\nabla u$ and $\nabla v$, the area density relative to $d\mu$ expands as
\begin{equation}
1-\tfrac{1}{2}\nabla u\cdot\nabla v-\tfrac{1}{8}|\nabla u|^2|\nabla v|^2+\cdots .
\label{eq:density}
\end{equation}
The second term is linear in the probe and yields Eq.~\eqref{eq:one} in the point limit. The third term is quadratic; its cross term between probes $C$ and $D$, integrated by parts (End Matter, \emph{The square law}), gives
\begin{equation}
\begin{aligned}
I(C{:}D\mid AS)&=t^4\int F_CF_D\,|\sigma_S|^2\,d\mu+O_\delta(t^6),\\
\sigma_S&=\tfrac{1}{2}\Big(\mathrm{Hess}\,W_S-\frac{\partial_zW_S}{z}\mathbf{1}\Big),
\end{aligned}
\label{eq:Q}
\end{equation}
where $\mathrm{Hess}\,W_S$ is the flat Euclidean Hessian matrix $(\partial_{y_a}\partial_{y_b}W_S)$ in $y=(x,z)$ and $|\sigma_S|^2=\mathrm{tr}\,\sigma_S^2$.

The trace-free symmetric matrix $\sigma_S$ is the shear per unit $t$ of the light rays leaving the unprobed surface toward increasing $u$. Choose an affine parameter $s$ with $du/ds=1$ at the surface; there the expansion $\theta$ vanishes, and in empty AdS the Raychaudhuri equation gives $d\theta/ds=-t^2|\sigma_S|^2$ at that point. The two probes thus sample a gravitational focusing rate---the square of a shear that is linear in $V_S$.

Near the probes, $W_S$ depends only on $z$ at leading order, and the shear reduces to
\begin{equation}
\sigma_S\simeq a_S\,z^{p-1}\,\mathrm{diag}(-1,\ldots,-1,p-1).
\label{eq:shear}
\end{equation}
Every distant source induces the same tensor structure near $y=0$, scaled solely by its amplitude, so two sources can cancel at leading order. In the scale-invariant annulus $\delta\ll r=|y|\ll 1$, the integrand of Eq.~\eqref{eq:Q} becomes $a_S^2$ times an angular factor times $dr/r$, producing the logarithm in Eq.~\eqref{eq:two}. In three bulk dimensions ($p=1$), the light rays have only one transverse direction, so the trace-free shear $\sigma_S$ vanishes identically and the effect disappears, consistent with Refs.~\cite{CD19,GGHH25a}.

\emph{How large?---}In the $\mathrm{AdS}_4$ geometry of Fig.~\ref{fig:reading}(d), the ratio of the two sides of Eq.~\eqref{eq:bound} at order $t^4$ rises from $0.7$ at $\delta=0.3$ to $1.2$ at $10^{-1}$, $2.2$ at $10^{-2}$, and $4.5$ at $10^{-4}$. Numerical solutions of the full nonlinear equations agree with Eq.~\eqref{eq:Q} and violate Eq.~\eqref{eq:bound} on strictly spacelike slices~\cite{SM}. The bound also fails without tuning the sources: for any two sources lying entirely in $X<0$ with positive strengths $a_1,a_2$, Eq.~\eqref{eq:bound} at leading logarithmic order demands $(a_1+a_2)^2\le a_1^2+a_2^2$, which is never true. It even suffices to take $E$ and $O$ as copies of $C$ and $D$, reflected in $X$ and translated sufficiently far in $x$~\cite{SM}.

\emph{All positive values occur.---}The amplitudes $1,0,0$ are only one choice. If source $j$ spans $-\frac{t}{2}h_jf_j<X<\frac{t}{2}(b_j-h_j)f_j$ with $0<h_j\le b_j$, then Eq.~\eqref{eq:two} holds with $a_S=\sum_jh_j-\sum_{j\in S}b_j$, allowing $a_\varnothing^2$, $a_E^2$, and $a_O^2$ to be chosen freely. Giving the sources their own tilt $\beta_s$ sets $R$. As the separation between copies of the experiment grows, the four correlations add over the copies; many copies make them large, and a fixed-point argument eliminates the remaining errors (End Matter, \emph{Exact values}). The outcome is exact: at fixed $L$ and $G_N$, for any four positive numbers $q_\varnothing,q_E,q_O,r_{EO}$, there exist regions in empty AdS with finitely many components satisfying
\begin{equation}
(Q_\varnothing,Q_E,Q_O,R)=(q_\varnothing,q_E,q_O,r_{EO}),
\label{eq:values}
\end{equation}
on a Cauchy slice that depends on the target.

Set $Q_E=Q_O=R=1$. Equation~\eqref{eq:bound} then requires $Q_\varnothing\le 3$. In the vacuum we can hold these three correlations at $1$ and give $Q_\varnothing$ any positive value. More generally, no function of these three bounds $Q_\varnothing$ from above.

By Eq.~\eqref{eq:values}, any universal linear inequality $\alpha_1Q_\varnothing+\alpha_2Q_E+\alpha_3Q_O+\alpha_4R\ge 0$ valid for all such regions must have $\alpha_i\ge 0$. In these four coordinates, strong subadditivity exhausts the linear constraints. Minimum cuts on graphs realize precisely the nonnegative quadruples obeying Eq.~\eqref{eq:bound}. The HRT construction extends to any number of probes and sources, simultaneously prescribing the correlations of all probe pairs given $A$ or $A$ with one source, and of all source pairs given $A$~\cite{SM}.

\emph{Facets.---}Equation~\eqref{eq:bound} follows from facets of the static cone but is not itself a facet. The vacuum violates infinitely many of these irredundant bounds. To see how, write the slack (right side minus left side) of Eq.~\eqref{eq:bound} as
\begin{equation*}
J=Q_E+Q_O+R-Q_\varnothing,
\end{equation*}
which simplifies to ten entropies after cancellation. Permuting the five regions and their complement groups static facets into orbits; with suitable labels, orbit~8 in Ref.~\cite{HC19} has slack $J-I(C{:}D)-I(E{:}O)$. Unlike the smooth-edged regions in $J$, the thin lenses $C,D,E,O$ have cusps at their rims, where entropies are sensitive to the regulator. Because the two extra mutual informations enter with minus signs, whenever they are nonnegative $J<0$ already violates orbit~8, and no cancellation of individual lens entropies is needed.

The second five-party facet we violate, orbit~5 of Ref.~\cite{HC19}, is the $(3,3)$ member of the toric family~\cite{CSWZ24,CLY24}. The toric inequalities are labeled by two odd integers $m,n$ not both equal to $1$, and their terms can be arranged on a tiling of a torus. Here we need the entropies of lens unions without $A$ to cancel. We use $m-1$ sources with $h_j=b_j=1$ and $n-1$ probes. As a regulator, for each fixed configuration of regions we place all edges on a common radial cutoff surface $z=\ell>0$ and remove the cutoff $\ell\to 0$ with the regions held fixed. When the lenses are small compared with their separations, no extremal surface ending on the cutoff surface connects two of them, so the isolated-lens entropies add and cancel~\cite{SM}.

The slack then becomes (End Matter, \emph{Toric facets})
\begin{equation}
-2t^4\binom{\tfrac{m+1}{2}}{2}\binom{\tfrac{n+1}{2}}{2}\big[\kappa_p\log(1/\delta)+O(1)\big]+O_\delta(t^6),
\label{eq:toric}
\end{equation}
for all odd $m,n\ge 3$. Thus every toric facet with both indices greater than one fails in empty AdS with this regulator.

\emph{Any boundary patch.---}Shrink the experiment toward a regular boundary point of another asymptotically AdS spacetime in the same dimension. Under the hypotheses summarized in the End Matter (\emph{Conditions for a patch}), including mutual achronality (no timelike separation) of competing surfaces with the boundary slice, the bulk geometry probed by the extremal surfaces approaches empty AdS and the four correlations in Eq.~\eqref{eq:bound} converge to their vacuum values, uniformly on the compact families of regions used in the construction~\cite{SM}. No field equation is needed. Thus, however small the patch, we can violate Eq.~\eqref{eq:bound} by any finite factor and realize every positive quadruple in Eq.~\eqref{eq:values} exactly. Orbit~8 fails whenever mutual information is nonnegative, while the toric argument in a patch needs one further assumption about cusps~\cite{SM}.

\emph{Consequences.---}When $J<0$, no graph with nonnegative edge weights, no hypergraph, and no stabilizer state can reproduce the ten entropies in $J$ to error below $|J|/10$ per entropy. For $Q_E=Q_O=R=1$ this lower bound is $(Q_\varnothing-3)/10$, which by Eq.~\eqref{eq:values} can be arbitrarily large. Stabilizer states are the standard states of quantum error correction. Tensor networks built from them can approximate every static holographic entropy, up to an overall scale~\cite{WW21}. But they all obey Eq.~\eqref{eq:bound}~\cite{LMRW13,SM}, so none can reproduce these vacuum entropies. Covariant graph constructions using cooperating time sheets~\cite{GGHH25b} or exposed regions~\cite{Zhao26} rely on additional geometric conditions. In four or more bulk dimensions, some such condition is necessary.

Applications of Eq.~\eqref{eq:bound} at unequal times need separate justification. The application in Ref.~\cite{BF26} concerns regions near one light cone. In the vacuum all four correlations vanish whenever every edge entering Eq.~\eqref{eq:bound} is a cut of the same light cone~\cite{CTT17,CTT18}, and the bound holds. Our probes and sources use two different null planes.

Strong subadditivity and monogamy of mutual information survive under the maximin hypotheses stated above~\cite{HHM13,Wall14}. In our setup, strong subadditivity requires at leading logarithmic order only that $a_S^2\ge 0$. The static bound asks for a relation between the squares of different amplitudes, and the vacuum does not provide one.

\emph{Note added.---}These violations were found independently and at the same time in Refs.~\cite{Canli26a,Canli26b}.

\emph{Acknowledgments.---}The author thanks Ning Bao, Guglielmo Grimaldi, Ren\'e Meyer, Sabrina Pasterski, Ionela Popa, Pratik Rath, Leo Shaposhnik, Wayne Weng, and the members of the OpenPhysics group for helpful discussions.

\emph{Data availability.---}The derivations, numerical values, and procedures for reproducing them are contained in this Letter and its Supplemental Material~\cite{SM}.

\emph{AI use disclosure.---}Claude (Anthropic) and Codex (OpenAI) helped with the derivations, with strengthening the results, and with editing. The author directed the work and read the derivations.

\onecolumngrid
\vspace{8pt}
\begin{center}
\textbf{\large End Matter}
\end{center}
\vspace{4pt}
\twocolumngrid

\emph{The square law.---}For a single-valued surface $(u(y),v(y))$ over $y$ with flat Euclidean gradients $\nabla u$ and $\nabla v$, the exact area density relative to $d\mu$ is $[(1-\frac{1}{2}\nabla u\cdot\nabla v)^2-\frac{1}{4}|\nabla u|^2|\nabla v|^2]^{1/2}$, which equals unity whenever $u=0$. For small $t$, an extremal surface exists near $X=T=0$. At $\beta=1$, its first-order fields are $u=tU$ and $v=tW_S$, where $U$ is the sum of the active probe fields $F_i$; by $(u,v)\to(-u,-v)$ symmetry, there are no order-$t^2$ corrections. The order-$t^3$ corrections vanish on the boundary; the dot product of each correction's gradient with $\nabla U$ or $\nabla W_S$ integrates to zero by parts, using Eq.~\eqref{eq:field} and the boundary decay in the Supplemental Material~\cite{SM}. Through order $t^4$, only the first-order fields enter Eq.~\eqref{eq:density}. In $I(C{:}D\mid AS)$ all terms depending on at most one probe (linear or quadratic) cancel, leaving the cross term of $|\nabla U|^2$:
\begin{equation}
\begin{aligned}
I(C{:}D\mid AS)={}&\frac{t^4}{4}\int (\nabla F_C\cdot\nabla F_D)\,|\nabla W_S|^2\,d\mu\\
&+O_\delta(t^6).
\end{aligned}
\label{eq:grad}
\end{equation}
With $\mathcal{L}=\nabla^2-(p/z)\partial_z$, direct differentiation gives $\mathcal{L}(F_CF_D)=2\nabla F_C\cdot\nabla F_D$ and $\mathcal{L}|\nabla W_S|^2=8|\sigma_S|^2$. Because $\mathcal{L}$ is symmetric with respect to $d\mu$ and boundary fluxes vanish by disjointness of supports, integrating by parts yields Eq.~\eqref{eq:Q}. Passing from $\beta=1$ to $1-\beta=t^4$ shifts each combination by $O_\delta(t^6)$, since every such combination is analytic in $\beta$ and starts at order $t^2$; local near-boundary terms cancel pointwise because at each $x$ at most one region moves the edge~\cite{SM}.

\emph{Coefficient and ratio.---}Because the sources stay away from $x=0$, near $y=0$ we can write $W_S=z^{p+1}M(y)$ with smooth $M$ and $(p+1)M(0)=2a_S$, which yields Eq.~\eqref{eq:shear}. For $r=|y|\gg\delta$, $F_CF_D\simeq N_p^2 z^{2p+2}/r^{4p}$. Inserting both into Eq.~\eqref{eq:Q} gives
\begin{equation}
\kappa_p=N_p^2\,p(p-1)\int_{S^{p-1},\,\omega_z>0}\omega_z^{3p}\,d\omega,\qquad \omega_z=\frac{z}{r}.
\label{eq:kappa}
\end{equation}
The profiles $V_E=-V_O$, with $V_O=\frac{1}{2}(f_E-f_O)$, have zero amplitude and opposite shear. Thus the two integrals in Eq.~\eqref{eq:Q} share the same finite limit as $\delta\to 0$,
\begin{equation}
\lambda=N_p^2\int\frac{z^{2p+2}}{|y|^{4p}}\,|\sigma_O|^2\,d\mu .
\label{eq:lambda}
\end{equation}
This constant is strictly positive because any decaying solution of Eq.~\eqref{eq:field} with vanishing shear vanishes identically. The $t^4$ coefficients of $Q_E$ and $Q_O$ therefore tend to $\lambda$, establishing Eq.~\eqref{eq:ratio}.

\emph{Exact values.---}Set $\sum_j h_j=\sqrt{q_\varnothing}$, $b_j=\sqrt{q_\varnothing}+\sqrt{q_j}$, and $h_j\propto b_j$, so that $a_\varnothing^2=q_\varnothing$ and $a_j^2=q_j$. Divide each probe profile by $[\kappa_p\log(1/\delta)]^{1/2}$ and assign the sources their own tilt $\beta_s$. At second order in the widths,
\begin{equation}
\begin{aligned}
R&=\tfrac{1}{4}t^2(1-\beta_s^2)\,b_Eb_O\,B_{EO},\\
B_{EO}&=(p+1)N_p\iint\frac{f_E(x)f_O(x')}{|x-x'|^{2p}}\,d^{p-1}x\,d^{p-1}x',
\end{aligned}
\label{eq:R}
\end{equation}
where $B_{EO}>0$, so choosing $1-\beta_s^2=4t^2r_{EO}/(b_Eb_OB_{EO})$ gives $R=t^4r_{EO}+O(t^6)$. The four correlations divided by $t^4$ differ from the target by $O(1/\log\delta^{-1})+O_\delta(t^2)$, uniformly across a small four-dimensional cube of target values centered at $(q_\varnothing,q_E,q_O,r_{EO})$. Now place $N_{\mathrm{c}}=t^{-4}$ widely separated copies of the experiment along a line. The perturbative surface estimates do not depend on $N_{\mathrm{c}}$, so the total error is $O(1/\log\delta^{-1})+O_\delta(N_{\mathrm{c}}^{-1/2})$ plus an interaction error that vanishes as the spacing grows at fixed $N_{\mathrm{c}}$. Choosing $\delta$, then an integer $N_{\mathrm{c}}$, and finally the spacing makes the actual correlations a continuous map on the cube arbitrarily close to the identity; Brouwer's fixed-point theorem ensures that the center is attained exactly.

\emph{Toric facets.---}Write the $(m,n)$ toric inequality without the complement $B$, using $m-1=2k$ sources and $n-1=2l$ probes. For a function $f$ on subsets of $\{1,\ldots,2k\}$, define $\nu_k f$ as its sum over contiguous (non-cyclic) intervals of length $k$, minus its sum over those of length $k+1$, minus $f(\varnothing)$. Telescoping yields
\begin{equation}
\nu_k f=\sum_{1\le j\le i\le k}I_f\big(i{:}k{+}j\mid [i{+}1,k{+}j{-}1]\big),
\label{eq:interval}
\end{equation}
with $[a,b]=\varnothing$ for $a>b$, where $I_f$ is Eq.~\eqref{eq:cmi} with $f$ in place of $S$. Let $\mathcal{S}(\mathcal{U},\mathcal{V})$ denote the entropy of $A$ together with all sources outside $\mathcal{U}$ and the probes in $\mathcal{V}$. Whenever the entropies of unions of sources and probes without $A$ add, the slack reduces to $(\nu_k\otimes e+e\otimes\nu_l+\nu_k\otimes\nu_l)\mathcal{S}$, with $e$ evaluating at $\varnothing$. At $\beta=1$ and $h_j=b_j$, the first two terms vanish because each involves only a single null displacement. In the third term, each of the $\binom{k+1}{2}\binom{l+1}{2}$ pairs of pairs contributes the cross term of Eq.~\eqref{eq:density}, giving Eq.~\eqref{eq:toric}. For $m=n=3$ the slack is $J$.

\emph{Which surface is the HRT surface?---}Let $\Sigma$ be any other proper spacelike extremal surface sharing the same edge, with compact conformal closure and no other ends. Each ambient coordinate $Y$ of the flat-space embedding of AdS obeys $\Delta_\Sigma Y=pY$, where $\Delta_\Sigma$ is the intrinsic Laplacian on $\Sigma$ ($\ge 0$ at minima), and the global embedding time $Y_{-1}=(1+z^2+|x|^2+X^2-T^2)/(2z)$ diverges to $+\infty$ at every end of $\Sigma$ (including spatial infinity). For any linear combination $Y$ that is nonnegative on the edge, adding $\varepsilon Y_{-1}$ ($\varepsilon>0$) forces any negative region of $Y+\varepsilon Y_{-1}$ into a compact interior set where $\Delta_\Sigma(Y+\varepsilon Y_{-1})<0$ rules out a negative minimum; letting $\varepsilon\to 0$ yields $Y\ge 0$ everywhere on $\Sigma$. Applied to supporting planes, this confines $\Sigma$ within a small multiple of $z$ of the surface $w=\Phi(y)$, where $w=(X,T)$. The relative displacement $\zeta=(w-\Phi)/z$, with Euclidean norm squared $|\zeta|^2=\zeta_X^2+\zeta_T^2$, then obeys
\begin{equation}
\tfrac{1}{2}\Delta_\Sigma|\zeta|^2\ge\tfrac{3}{4}\,p\,|\zeta|^2,
\label{eq:unique}
\end{equation}
without any assumption on the slope of $\Sigma$. Applying the same $\varepsilon Y_{-1}$ barrier to $|\zeta|^2-\varepsilon Y_{-1}$ excludes a positive interior maximum, so $\zeta=0$ as $\varepsilon\to 0$ and $\Sigma$ lies in that surface. As an extremal surface it covers $w=\Phi(y)$ a constant number of times, and least area selects a single cover~\cite{SM}. The same linear functions place this surface and the boundary slice on one spacelike bulk slice, establishing the homology condition~\cite{SM}.

\emph{Conditions for a patch.---}Near the chosen boundary point, write $x^\mu=(x,X,T)$ and $g=L^2z^{-2}(dz^2+g_{\mu\nu}\,dx^\mu dx^\nu)$, where $g_{\mu\nu}=\eta_{\mu\nu}$ at the point, $g_{\mu\nu}(z,x^\mu)$ is $C^{2,\alpha}$ up to $z=0$ for some $0<\alpha<1$ (smooth in the interior), and the boundary metric $g_{\mu\nu}|_{z=0}$ is smooth. Assume that the conformally completed spacetime is globally hyperbolic with timelike boundary, and that the patch lies inside a causally convex chart with timelike $T$ lines and a spacelike Cauchy surface tangent to $T=0$ and normal to the boundary at the point. Competing extremal surfaces are assumed achronally separated from the boundary slice, as part of the homology condition.

After mapping the vacuum experiment into a small hemisphere around the point, let $\tilde{r}=(|x|^2+X^2+z^2)^{1/2}$ be the Euclidean distance from the point in this chart. Around the experiment we choose the boundary slice to include points slightly earlier in two opposite spatial directions and slightly later in two opposite directions orthogonal to these; achronality confines every competitor in an annulus to $|T|/\tilde{r}\le c<1$, and a maximum principle then excludes every competitor from a band of the annulus. On the inner side of this band, the vacuum uniqueness and response arguments apply with small corrections~\cite{SM}.


\begin{thebibliography}{32}
\bibitem{RT06} S. Ryu and T. Takayanagi, Holographic derivation of entanglement entropy from the anti--de Sitter space/\allowbreak conformal field theory correspondence, \href{https://doi.org/10.1103/PhysRevLett.96.181602}{Phys. Rev. Lett. \textbf{96}, 181602 (2006)}.
\bibitem{HRT07} V. E. Hubeny, M. Rangamani, and T. Takayanagi, A covariant holographic entanglement entropy proposal, \href{https://doi.org/10.1088/1126-6708/2007/07/062}{J. High Energy Phys. \textbf{07} (2007) 062}.
\bibitem{HHM13} P. Hayden, M. Headrick, and A. Maloney, Holographic mutual information is monogamous, \href{https://doi.org/10.1103/PhysRevD.87.046003}{Phys. Rev. D \textbf{87}, 046003 (2013)}.
\bibitem{BNOSSW15} N. Bao, S. Nezami, H. Ooguri, B. Stoica, J. Sully, and M. Walter, The holographic entropy cone, \href{https://doi.org/10.1007/JHEP09(2015)130}{J. High Energy Phys. \textbf{09} (2015) 130}.
\bibitem{HT07} M. Headrick and T. Takayanagi, A holographic proof of the strong subadditivity of entanglement entropy, \href{https://doi.org/10.1103/PhysRevD.76.106013}{Phys. Rev. D \textbf{76}, 106013 (2007)}.
\bibitem{HC19} S. Hern\'andez-Cuenca, Holographic entropy cone for five regions, \href{https://doi.org/10.1103/PhysRevD.100.026004}{Phys. Rev. D \textbf{100}, 026004 (2019)}, Table~I.
\bibitem{GH26} G. Grimaldi and M. Headrick, Holographic entropy inequalities \& typical states, \href{https://arxiv.org/abs/2610.33905v1}{arXiv:2610.33905v1}.
\bibitem{CD19} B. Czech and X. Dong, Holographic entropy cone with time dependence in two dimensions, \href{https://doi.org/10.1007/JHEP10(2019)177}{J. High Energy Phys. \textbf{10} (2019) 177}.
\bibitem{GGHH25a} B. Grado-White, G. Grimaldi, M. Headrick, and V. E. Hubeny, Testing holographic entropy inequalities in $2+1$ dimensions, \href{https://doi.org/10.1007/JHEP01(2025)065}{J. High Energy Phys. \textbf{01} (2025) 065}.
\bibitem{GHH26} G. Grimaldi, M. Headrick, and V. E. Hubeny, A new characterization of the holographic entropy cone, \href{https://doi.org/10.21468/SciPostPhys.20.4.122}{SciPost Phys. \textbf{20}, 122 (2026)}.
\bibitem{GHHS26} G. Grimaldi, M. Headrick, V. E. Hubeny, and P. Shteyner, Combinatorial properties of holographic entropy inequalities, \href{https://arxiv.org/abs/2601.09987v2}{arXiv:2601.09987v2}.
\bibitem{CFWX26} B. Czech, Y. Feng, X. Wu, and M. Xie, Holographic entropy inequalities pass the majorization test, \href{https://doi.org/10.21468/SciPostPhys.21.2.048}{SciPost Phys. \textbf{21}, 048 (2026)}.
\bibitem{Wall14} A. C. Wall, Maximin surfaces, and the strong subadditivity of the covariant holographic entanglement entropy, \href{https://doi.org/10.1088/0264-9381/31/22/225007}{Classical Quantum Gravity \textbf{31}, 225007 (2014)}.
\bibitem{RW18} M. Rota and S. J. Weinberg, New constraints for holographic entropy from maximin: A no-go theorem, \href{https://doi.org/10.1103/PhysRevD.97.086013}{Phys. Rev. D \textbf{97}, 086013 (2018)}.
\bibitem{Ingleton71} A. W. Ingleton, Representation of matroids, in \emph{Combinatorial Mathematics and its Applications}, Proceedings of the Oxford Conference, 1969, edited by D. J. A. Welsh (Academic Press, London, 1971), pp.~149--167.
\bibitem{SM} See the Supplemental Material, included with this submission, for the static relabeling, the bound for stabilizer states, the boundary slice, existence and selection of the extremal surfaces, the response calculation, the exact values, the toric facets, the boundary patch, and numerical checks. It includes Refs.~\cite{Sorce19,FLP16,GT01,FF60}.
\bibitem{BF26} N. Bao and C. Ferko, Beyond strong subadditivity: Holographic entropy inequalities along renormalization group flows, \href{https://arxiv.org/abs/2608.25287v1}{arXiv:2608.25287v1}, Eqs.~(4.2) and (4.3). The assumption is stated in Secs.~1 and 4.1.
\bibitem{CTT17} H. Casini, E. Test\'e, and G. Torroba, Modular Hamiltonians on the null plane and the Markov property of the vacuum state, \href{https://doi.org/10.1088/1751-8121/aa7eaa}{J. Phys. A \textbf{50}, 364001 (2017)}.
\bibitem{CTT18} H. Casini, E. Test\'e, and G. Torroba, All the entropies on the light-cone, \href{https://doi.org/10.1007/JHEP05(2018)005}{J. High Energy Phys. \textbf{05} (2018) 005}.
\bibitem{NSV18} D. Neuenfeld, K. Saraswat, and M. Van Raamsdonk, Positive gravitational subsystem energies from CFT cone relative entropies, \href{https://doi.org/10.1007/JHEP06(2018)050}{J. High Energy Phys. \textbf{06} (2018) 050}.
\bibitem{CSWZ24} B. Czech, S. Shuai, Y. Wang, and D. Zhang, Holographic entropy inequalities and the topology of entanglement wedge nesting, \href{https://doi.org/10.1103/PhysRevD.109.L101903}{Phys. Rev. D \textbf{109}, L101903 (2024)}.
\bibitem{CLY24} B. Czech, Y. Liu, and B. Yu, Two infinite families of facets of the holographic entropy cone, \href{https://doi.org/10.21468/SciPostPhys.17.3.084}{SciPost Phys. \textbf{17}, 084 (2024)}.
\bibitem{WW21} M. Walter and F. Witteveen, Hypergraph min-cuts from quantum entropies, \href{https://doi.org/10.1063/5.0043993}{J. Math. Phys. \textbf{62}, 092203 (2021)}.
\bibitem{LMRW13} N. Linden, F. Mat\'u\v{s}, M. B. Ruskai, and A. Winter, The quantum entropy cone of stabiliser states, in \href{https://doi.org/10.4230/LIPIcs.TQC.2013.270}{\emph{Proceedings of TQC 2013}, LIPIcs Vol.~22 (Schloss Dagstuhl, 2013)}, pp.~270--284.
\bibitem{GGHH25b} B. Grado-White, G. Grimaldi, M. Headrick, and V. E. Hubeny, Minimax surfaces and the holographic entropy cone, \href{https://doi.org/10.1007/JHEP05(2025)104}{J. High Energy Phys. \textbf{05} (2025) 104}.
\bibitem{Zhao26} B. Zhao, Graph models for covariant holographic entropy I, \href{https://arxiv.org/abs/2602.04888v2}{arXiv:2602.04888v2}.
\bibitem{Canli26a} A. Canli, Holographic entropies of regions near a null plane violate a static entropy inequality, preprint, posted 23 December 2026, \href{https://github.com/arhancanli/quantavane-hrt-entropy-cone-violation}{github.com/arhancanli/\allowbreak quantavane-hrt-entropy-cone-violation}.
\bibitem{Canli26b} A. Canli, Which static entropy inequalities fail for holographic entropies near a null plane?, preprint, posted 24 December 2026, \href{https://github.com/arhancanli/quantavane-hrt-inequality-map}{github.com/arhancanli/\allowbreak quantavane-hrt-inequality-map}.
\bibitem{Sorce19} J. Sorce, Holographic entanglement entropy is cutoff-covariant, \href{https://doi.org/10.1007/JHEP10(2019)015}{J. High Energy Phys. \textbf{10} (2019) 015}.
\bibitem{FLP16} T. Faulkner, R. G. Leigh, and O. Parrikar, Shape dependence of entanglement entropy in conformal field theories, \href{https://doi.org/10.1007/JHEP04(2016)088}{J. High Energy Phys. \textbf{04} (2016) 088}.
\bibitem{GT01} D. Gilbarg and N. S. Trudinger, \href{https://doi.org/10.1007/978-3-642-61798-0}{\emph{Elliptic Partial Differential Equations of Second Order}} (Springer, Berlin, 2001), Chap.~6.
\bibitem{FF60} H. Federer and W. H. Fleming, Normal and integral currents, \href{https://doi.org/10.2307/1970227}{Ann. Math. \textbf{72}, 458 (1960)}.
\end{thebibliography}
\end{document}

\makeatletter\def\baselinestretch{1.05}\makeatother\normalsize

\title{Supplemental Material for ``The Vacuum Violates Holographic Entropy Inequalities''}
\author{Houssam Ennoura}
\affiliation{Department of Physics and Astronomy, Texas A\&M University, College Station, Texas 77843, USA}
\maketitle

Equation numbers without an S refer to the Letter. We call the conditional mutual informations of the probes and of the sources readings. Reference numbers refer to the list at the end of this document. Entropies and areas are in units of $L^p/(4G_N)$ with $L=1$, for bulk dimension $p+2$ and integer $p\ge2$. We use $u=T+X$, $v=T-X$, $y=(x,z)$, $d\mu=z^{-p}d^py$, and $\mathcal L=\nabla^2-(p/z)\partial_z$. Gradients, scalar products, and norms are Euclidean unless a subscript indicates otherwise. We write $D^2F=(\partial_{y_i}\partial_{y_j}F)$ for the flat Hessian in $y$ (denoted $\mathrm{Hess}\,W_S$ in the Letter) and $|\sigma|^2=\mathrm{tr}(\sigma^t\sigma)$ for the squared matrix norm. In Secs.~\ref{sec:graphs} and \ref{sec:unique} we write $q=(X,T)$ (denoted $w=(X,T)$ in the Letter). The letters $c,c',\ldots$ denote positive constants that may change from line to line. A constant in $O_\delta$ may depend on the probe size $\delta$ and on the profiles.

Sections \ref{sec:static}--\ref{sec:values} contain the argument of the Letter, covering the static bound, the regions, the extremal graphs, the square law, the ratio, a second arrangement, and the exact values. Section \ref{sec:unique} shows that the graphs are the HRT surfaces. Sections \ref{sec:facets} and \ref{sec:wall} treat the facets. Sections \ref{sec:patch} and \ref{sec:isolated} treat a boundary patch of another spacetime. Section \ref{sec:ssa} shows that strong subadditivity is a separate physical input. Section \ref{sec:num} describes numerical checks. Sections \ref{sec:static}--\ref{sec:wall} concern empty AdS and assume neither strong subadditivity nor a causal property of competing surfaces, except where stated.

\emph{Which surfaces compete.} The entropy of a region is the least area among spacelike extremal surfaces that have the prescribed edge, no other ends, and no free boundary, and that bound the region with unit multiplicity on an achronal slice containing the whole boundary slice. The surfaces are proper in the universal cover and have compact closure in the conformal completion, meeting the conformal boundary only at the prescribed edge. For the plane this includes its point at spatial infinity. We allow interior singularities of the kind that occur for area minimizers by admitting stationary integral surfaces whose tangent traces are locally integrable. Extra closed pieces cannot lower the area. Combinations of entropies are formed with a common radial cutoff before the cutoff is removed.

\section{The static bound}\label{sec:static}

``Static'' refers to the RT prescription for regions at a moment of time symmetry. Empty AdS itself is static and violates the bound for regions at unequal times.

\subsection{Proof}

Let $B$ purify $ACDEO$ and put $J=Q_E+Q_O+R-Q_\varnothing$. The terms $S_A$, $S_{AE}$, and $S_{AO}$ cancel, and
\begin{equation}
J=S_{ACD}+S_{ACE}+S_{ACO}+S_{ADE}+S_{ADO}
 -S_{ACDE}-S_{ACDO}-S_{AEO}-S_{AC}-S_{AD}.
\label{eq:J10}
\end{equation}
We prove $J\ge0$ for minimum cuts on a graph with nonnegative edge weights by the contraction method of Ref.~\cite{BNOSSW15}.

Choose a minimum cut for each of the five positive terms. At each vertex record one bit per cut, equal to one on the region side. Call the bit of $ACD$ the flag. Arrange the other four in a grid with rows $C,D$ and columns $E,O$, so that the cell $(C,E)$ is the bit of $ACE$, and so on. Now define five output bits, in the order $ACDE$, $ACDO$, $AEO$, $AC$, $AD$.
\begin{itemize}
\item \emph{Flag off.} Set output bit 1 if column $E$ is nonempty and bit 2 if column $O$ is nonempty. If $k$ columns are full, set the first $k$ of the bits $3,4$.
\item \emph{Flag on.} Set bit 1. If $k$ rows are nonempty, set the first $k$ of the bits $2,3$. Set bit 4 if row $C$ is full and bit 5 if row $D$ is full.
\end{itemize}
A column or row with $n$ occupied cells contributes $n$ output bits in total. The number of output bits set is therefore the number of occupied cells plus the flag. At fixed flag, occupying one more cell removes no output bit. Raising the flag removes none either. Bit 2 survives because an occupied column meets a row, bit 3 because a full column meets both rows, and bit 4 because two full columns fill row $C$. Hence changing one input bit changes exactly one output bit, and Hamming distances do not increase. The map gives the required terminal labels, as shown below.
\begin{equation*}
\begin{array}{c|cccccc}
 & A & B & C & D & E & O\\ \hline
\text{input }(ACD,ACE,ACO,ADE,ADO) & 11111 & 00000 & 11100 & 10011 & 01010 & 00101\\
\text{output }(ACDE,ACDO,AEO,AC,AD) & 11111 & 00000 & 11010 & 11001 & 10100 & 01100
\end{array}
\end{equation*}
Each output bit thus defines an admissible cut for the corresponding negative term. Summing the Hamming distances over edges with their weights shows that these five cuts cost no more than the five chosen minimum cuts. This proves $J\ge0$. The same relabeling applies to the cells cut out by minimal surfaces in one Riemannian geometry, with interface areas as weights.

If a graph reproduces each of the ten entropies up to an error $\eta$, then $J\ge-10\eta$. A finite negative $J$ therefore excludes approximate graph models with $\eta<|J|/10$.

\subsection{Graphs realize every value that the bound allows}

Take two probes $C,D$ and any number $m\ge2$ of sources $E_i$, and put
\begin{equation}
x=I(C{:}D\mid A),\qquad y_i=I(C{:}D\mid AE_i),\qquad r_{ij}=I(E_i{:}E_j\mid A).
\end{equation}
By the previous subsection minimum cuts obey $x\le y_i+y_j+r_{ij}$ for all $i<j$, and all entries are nonnegative. Conversely, every such list of values occurs. For $m=2$ this is the statement in the Letter that graphs realize exactly the nonnegative values that obey Eq.~\Lbound.

To see this, let a bit for each of $C,D,E_i$ say whether it belongs to the region, with $A$ always inside and $B$ always outside. A star with one center, edges of weight $w_j/2$ to the terminals $j$, and suitable nonnegative weights to $A$ and $B$ has the cut function
\begin{equation}
\min\Big(\sum_jw_ju_j,\ T_*\Big)+\text{(affine function of the bits $u_j$)},\qquad w_j\ge0,\quad T_*\ge0 .
\end{equation}
The affine function drops out of all conditional mutual informations. Independent stars add. Let $c,d,e_i$ be the bits and $(\cdot)_+$ the positive part, and use the three kinds of stars
\begin{equation}
\begin{gathered}
\min\Big(x(c+d)+\sum_i(x-y_i)_+e_i,\ x\Big),\\
(y_i-x)_+\min(c+d+e_i,2),\qquad
\big[r_{ij}-(x-y_i-y_j)_+\big]\min(e_i+e_j,1).
\end{gathered}
\end{equation}
The first gives the readings $x$, $\min(x,y_i)$, and $(x-y_i-y_j)_+$. The second adds $(y_i-x)_+$ to the reading $y_i$ and nothing else. The third corrects $r_{ij}$ alone. All weights are nonnegative exactly when the stated inequalities hold.

\subsection{Stabilizer states and hypergraphs obey the same bound}

Let $\psi$ be a pure stabilizer state of $ABCDEO$. Each party may contain several systems of any finite dimensions. The stabilizer group $\mathcal G$ is a finite abelian group of generalized Pauli operators, and its order is the total dimension. For a set $X$ of parties let $d_X$ be its dimension, $X^{\mathrm c}$ its complement, and $g_X$ the restriction of the Pauli labels of $g\in\mathcal G$ to $X$. The reduced state on $X$ is proportional to a projector of rank $d_X/|\mathcal G_X|$, where $\mathcal G_X$ contains the elements of $\mathcal G$ that act trivially outside $X$. Let $n_X$ be the number of distinct restrictions $g_X$. Then $n_X=|\mathcal G|/|\mathcal G_{X^{\mathrm c}}|$, and $S_X=S_{X^{\mathrm c}}$ gives~\cite{LMRW13}
\begin{equation*}
S_X=\log\frac{d_{X^{\mathrm c}}}{|\mathcal G_{X^{\mathrm c}}|}=\log n_X-\log d_X .
\end{equation*}
For uniformly random $g\in\mathcal G$, $\log n_X$ is the Shannon entropy of $g_X$. The terms $\log d_X$ add over parties and cancel in every conditional mutual information. All conditional mutual informations of $\psi$ are therefore those of the random variables $g_A,g_C,g_D,g_E,g_O$.

Given $g_A$, the element $g$ is uniform on a coset of the subgroup $\mathcal N\subseteq\mathcal G$ of elements with trivial restriction to $A$. A translation takes the coset to $\mathcal N$ and changes no entropy. We may thus drop the condition on $A$ and take $g$ uniform on $\mathcal N$. Let $\mathcal N_X\subseteq\mathcal N$ be the elements with trivial restriction to $X$, and let $c$ be the class of $g$ in $\mathcal N/(\mathcal N_C\mathcal N_D)$. It is a function of $g_C$ and also of $g_D$. Counting elements gives
\begin{equation*}
I(g_C{:}g_D)=\log\frac{|\mathcal N|\,|\mathcal N_C\cap\mathcal N_D|}{|\mathcal N_C|\,|\mathcal N_D|}=\log\frac{|\mathcal N|}{|\mathcal N_C\mathcal N_D|}=H(c),
\end{equation*}
with $H$ the Shannon entropy. Since $c$ is a function of both variables, $I(g_C{:}g_D\mid g_E)\ge H(c\mid g_E)$, and likewise for $O$. Finally,
\begin{equation*}
\begin{aligned}
H(c)-H(c\mid g_E)-H(c\mid g_O)&\le I(c{:}g_E)-I(c{:}g_E\mid g_O)\\
&=I(g_E{:}g_O)-I(g_E{:}g_O\mid c)\le I(g_E{:}g_O).
\end{aligned}
\end{equation*}
Together these relations give $Q_\varnothing\le Q_E+Q_O+R$, which is Eq.~\Lbound. A mixed stabilizer state of $ACDEO$ is covered by letting $B$ purify it.

The bound is linear, so it holds on the closed convex cone generated by the entropies of stabilizer states. This cone contains the minimum cuts of every hypergraph with nonnegative weights~\cite{WW21}, so hypergraphs obey it too. A stabilizer state or hypergraph that reproduces the ten entropies in Eq.~\eqref{eq:J10} up to an error $\eta$ has $J\ge-10\eta$, as for graphs.

\section{The regions and the slice}\label{sec:slice}

\subsection{Edges}

We allow $n\ge2$ probes $P_a$ and $m\ge2$ sources $E_i$. Let $f_a(x)$ and $g_i(x)$ be smooth, nonnegative, nonzero functions with supports in disjoint closed balls. Over each point $x$ the regions are the intervals
\begin{equation}
\begin{aligned}
P_a:&\quad 0<X<\tfrac t2f_a, &T&=\beta_pX,\\
E_i:&\quad -\tfrac t2h_ig_i<X<\tfrac t2(b_i-h_i)g_i, &T&=-\beta_sX,
\end{aligned}
\qquad 0<h_i\le b_i,\quad t>0 .
\label{eq:lens}
\end{equation}
The region $A$ is the left side, up to the left end of each interval and up to $X=0$ elsewhere. The region $B$ is the rest of the right side. In the Letter the probes are $C,D$, the sources are $E,O$ with $g_E=f_E$ and $g_O=f_O$, the tilts are $\beta_p=\beta_s=\beta$, and first $b_j=1$, $h_j=\frac12$. In a union we fill shared faces and take the interior.

Let $S$ be the set of sources and $\mathcal V$ the set of probes in a region that contains $A$. The region has a single edge, the graph
\begin{equation}
X=\tfrac t2(f_{\mathcal V}-V_S),\quad T=\tfrac t2(\beta_pf_{\mathcal V}+\beta_sV_S),\qquad
f_{\mathcal V}=\sum_{a\in\mathcal V}f_a,\quad
V_S=\sum_i\big(h_i-b_i\mathbf 1_{i\in S}\big)g_i .
\label{eq:edge}
\end{equation}
At most one term is nonzero at each $x$. The edge is smooth, because the profiles join the plane smoothly. At $\beta_p=\beta_s=1$ it is
\begin{equation}
(u,v)=t\,(f_{\mathcal V},V_S).
\label{eq:null}
\end{equation}
The two faces of an isolated lens meet tangentially at its rim. Isolated lenses enter only in Secs.~\ref{sec:facets}, \ref{sec:wall}, and \ref{sec:isolated}.

\subsection{One spacelike slice}

Choose a smooth function $\theta(x)$ of compact support, equal to $\arcsin\beta_p$ on the probe balls and to $-\arcsin\beta_s$ on the source balls, with values between these numbers. For fixed balls its gradient can be bounded uniformly in the tilts. Choose a smooth $\chi(X)$ of compact support with $|\chi'|\le1$, equal to $X$ over the range of the intervals. If $t$ is small, $\|\chi\|_\infty$ can be made small enough that $\|\chi\|_\infty\|D\theta\|_\infty<1$. Then $T=T_b(x,X)=\chi(X)\sin\theta(x)$ contains all the regions, and
\begin{equation}
|DT_b|^2\le\sin^2\theta+\chi^2\cos^2\theta\,|D\theta|^2
=1-(1-\chi^2|D\theta|^2)\cos^2\theta<1 .
\label{eq:slope}
\end{equation}
The graph is bounded and has slope strictly below one, so it is a Cauchy surface of Minkowski space. It agrees with $T=0$ near spatial infinity and extends smoothly to the boundary cylinder. There its projection to the spatial sphere is a local diffeomorphism. It has degree one, as one sees by scaling $T_b$ to zero. It is therefore a spacelike graph over the sphere and a Cauchy surface of the cylinder.

\section{The extremal graphs}\label{sec:graphs}

\subsection{Equation and linear extension}

Write $q=(X,T)=\Phi(y)$, $\eta=\mathrm{diag}(1,-1)$, and $h=\mathbf 1+D\Phi^t\eta D\Phi$. The induced metric is $z^{-2}h$, the area density relative to $d\mu$ is $\sqrt{\det h}$, and the surface is extremal if
\begin{equation}
\mathcal E(\Phi)=z\,h^{ij}\partial_i\partial_j\Phi-p\,\partial_z\Phi=0 .
\label{eq:E}
\end{equation}
The linear equation $\mathcal LF=0$ with boundary value $f$ has the decaying solution
\begin{equation}
F_f(x,z)=N_p\int\frac{z^{p+1}f(x')}{(|x-x'|^2+z^2)^p}\,d^{p-1}x',\qquad
N_p=\frac{\Gamma(p)}{\pi^{(p-1)/2}\,\Gamma(\frac{p+1}2)} .
\label{eq:F}
\end{equation}
Indeed $\mathcal L(z^kR^{-n})=k(k-1-p)z^{k-2}R^{-n}+n(n+2-2k)z^kR^{-n-2}$ for $R^2=|x-x'|^2+z^2$, and both coefficients vanish for $k=p+1$, $n=2p$. The constant $N_p$ normalizes the kernel to unit integral, and scaling gives the boundary value. For smooth compactly supported $f$ the first two derivatives of $F_f$ and $\partial_zF_f/z=\nabla^2F_f/p$ are bounded. Away from the support of $f$, $F_f=O(z^{p+1})$, with one power of $z$ lost per $z$ derivative. At large $r=|y|$ the derivatives of order $k\le2$ are $O(z^{p+1-k}r^{-2p})$.

\subsection{A small graph, uniformly in the number of copies}

Section \ref{sec:values} uses many distant copies of one experiment. We therefore need constants that do not depend on the number of copies. Call a finite set of lenses with fixed profiles a pattern. Consider finitely many translates of patterns from a fixed finite list, with centers $a_j$ on a line and separations at least $D_0$. Put
\begin{equation}
\nu=p-\tfrac12,\qquad w_j=\frac{2z}{1+|x-a_j|^2+z^2},\qquad W=\sum_jw_j^\nu .
\label{eq:W}
\end{equation}
Each $w_j$ is the hyperbolic secant of the distance to $(a_j,1)$ in the metric $z^{-2}dy^2$ on $\mathbb H^p$. At a given point the nearest center contributes at most one to $W$. The others contribute $O(D_0^{-\nu})$ in total, because $\nu>1$. So $W$ is bounded independently of the number of copies.

Let the edge be $q=b(x)$ with $b=O(t)$ together with its derivatives. We treat at the same time the conformal boundary, $\ell=0$, and a radial cutoff surface $z=\ell>0$ on which $\Phi=b$ is prescribed.

\emph{Local expansion.} Near $z=0$ put $\mathcal P=b+\mathcal P_2+\cdots+\mathcal P_p$, where $\mathcal P_j$ is homogeneous of degree $j$ in $(z,\ell)$ and vanishes at $z=\ell$. At degree $j-1$ the new contribution to Eq.~\eqref{eq:E} is $(z\partial_z^2-p\partial_z)\mathcal P_j$. It can cancel the residual of the lower terms, because this operator maps
\begin{equation}
\frac{(z^k-\ell^k)\,\ell^{j-k}}{k(k-1-p)}\ \longmapsto\ z^{k-1}\ell^{j-k},\qquad 2\le k\le j\le p,
\end{equation}
and the denominators do not vanish. The residual stays divisible by $z$, so no $k=1$ is needed. Indeed, $\partial_z\mathcal P=O(tz)$, $h^{zz}=1+O(z^2)$, and $h^{x_iz}=O(z)$. The coefficients are local analytic functions of derivatives of $b$. The recursion stops before the order $z^{p+1}$, where nonlocal data appear. Cut $\mathcal P$ off smoothly between $z=1$ and $z=2$. Then $\mathcal E(\mathcal P)=O(tz^p)$ near $z=0$, because $\ell\le z$, and $\mathcal E(\mathcal P)=O(tW)$ everywhere.

\emph{Global correction.} Put $\Phi=\mathcal P+z\xi$, with $\xi=0$ on a cutoff surface. The linearization of Eq.~\eqref{eq:E} at zero in $\xi$ is $\mathcal M\xi$ with $\mathcal M=\Delta_{\mathbb H^p}-p$, and
\begin{equation}
\mathcal Mw_j^b=(b+1)\big(b-p-b\,w_j^2\big)w_j^b,\qquad\text{so}\qquad
\mathcal MW\le-(\nu+1)(p-\nu)W<0 .
\label{eq:weight}
\end{equation}
Comparison with multiples of $W$ bounds solutions with zero data on exhausting domains. Interior and flat-boundary Schauder estimates~\cite{GT01} in hyperbolic charts of fixed size, where $W$ varies by a bounded factor, then give an inverse of $\mathcal M$ from $WC^{0,\alpha}$ to $WC^{2,\alpha}$, $0<\alpha<1$. Its bound does not depend on $\ell$ or on the number of copies. In these charts $D(z\xi)$ and $zD^2(z\xi)$ carry the weight $W$. Since $W$ is bounded, the derivative of Eq.~\eqref{eq:E} differs from $\mathcal M$ by a small operator on a small ball. The analytic implicit function theorem gives, for $t$ below a threshold that depends only on the list of patterns, a unique small solution with
\begin{equation}
\|\xi/W\|_{2,\alpha}\le c\,t,\qquad |D\Phi|+z|D^2\Phi|\le c\,t .
\label{eq:est}
\end{equation}
It is analytic in the amplitudes of the edge data, also for small complex amplitudes. As $\ell\to0$ the cutoff-surface solutions converge on compact sets to the solution with $\ell=0$, by compactness and uniqueness.

\subsection{Finite combinations}\label{sec:finite}

We call a signed combination of areas \emph{smooth} if it contains only regions with the edges in Eq.~\eqref{eq:edge} and if its coefficients annihilate constants and functions of a single region. At each $x$ at most one region can move the edge, so in a smooth combination all local data cancel pointwise. Every $I(P_a{:}P_b\mid AE_S)$ and $I(E_i{:}E_j\mid AE_S)$ is a smooth combination, and so are $J$ and the sums in Sec.~\ref{sec:facets}.

The area density $\sqrt{\det h}$ has vanishing derivative at $D\Phi=0$. By Eq.~\eqref{eq:est},
\begin{equation}
\big|\sqrt{\det h(\Phi)}-\sqrt{\det h(\mathcal P)}\big|\le c\,t^2W,\qquad
\int w_j^\nu d\mu=|S^{p-1}|\int_0^\infty(\operatorname{sech}\varrho)^\nu\sinh^{p-1}\!\varrho\,d\varrho<\infty ,
\label{eq:dens}
\end{equation}
since $\nu>p-1$. The integral of $W$ grows linearly with the number of copies, unlike its maximum. The densities of the $\mathcal P$'s are local and cancel in a smooth combination. Smooth combinations are therefore finite. They converge as the cutoff is removed. They are the same for a cutoff surface that is moved to $z=0$ and for the true graphs cut at $z=\ell$. They are analytic in the edge data, because Eq.~\eqref{eq:dens} holds for small complex amplitudes too. In particular they are analytic in $\beta_p,\beta_s$ near one, since the edge in Eq.~\eqref{eq:edge} is linear in the tilts.

The same values result from the smooth global cutoff $2z/(1+|y|^2+\Phi^t\eta\Phi)\ge a$. For a fixed array, replacing $\Phi$ by $\mathcal P$ in this function changes it by a relative amount $O(w^{1+\nu})$ with $w=2z/(1+|y|^2)$. This moves the cutoff surface through a volume $O(a^{1-p}a^{1+\nu})\to0$. The cutoff evaluated on $\mathcal P$ is local and cancels as before. See also Ref.~\cite{Sorce19}.

\subsection{Only linear fields enter through fourth order}\label{sec:quartic}

Take $\ell=0$. Reflection $(X,T)\to(-X,-T)$ makes $\Phi$ odd in $t$ and every area even. At $\beta_p=\beta_s=1$ the first-order fields in $(u,v)$ are $t(U,W_S)$ with $U=F_{f_{\mathcal V}}$ and $W_S=F_{V_S}$. With flat gradients $\nabla u,\nabla v$ one has $h=\mathbf 1-\frac12(\nabla u\,\nabla v^t+\nabla v\,\nabla u^t)$ and
\begin{equation}
\sqrt{\det h}=\sqrt{(1-\tfrac12\nabla u\cdot\nabla v)^2-\tfrac14|\nabla u|^2|\nabla v|^2}
=1-\tfrac12\nabla u\cdot\nabla v-\tfrac18|\nabla u|^2|\nabla v|^2+O(|\nabla u|^3|\nabla v|^3) .
\label{eq:deth}
\end{equation}
If $f_{\mathcal V}=0$ or $V_S=0$, the single null displacement solves Eq.~\eqref{eq:E} exactly with $h=\mathbf 1$, and the area density is that of the plane.

Let $K$ be the third-order correction to $u$ or to $v$. On each support only one null coordinate of the edge is nonzero. There $h=\mathbf 1$ in the recursion for $\mathcal P$, so $\mathcal P$ is linear in the data. Hence $K=O(zW)$ with gradient $O(W)$. For a bounded-gradient solution $\mathcal LG=0$ insert a cutoff $\psi$ on large hyperbolic balls with $|D\psi|\le c/z$. Then
\begin{equation}
\int\psi\,\nabla K\cdot\nabla G\,d\mu=-\int K\,\nabla\psi\cdot\nabla G\,d\mu\ \to\ 0
\end{equation}
by Eq.~\eqref{eq:dens}. The only contributions from $K$ to the area at order $t^4$ are integrals of $\nabla K$ dotted with a first-order gradient. These integrals vanish. Through order $t^4$ every smooth combination is therefore given by Eq.~\eqref{eq:deth} with $\nabla u=t\nabla U$ and $\nabla v=t\nabla W_S$. The error is $O_\delta(t^6)$.

Choosing $1-\beta_p$ and $1-\beta_s$ equal to $t^4$ instead of zero costs $O_\delta(t^6)$ in each smooth combination, because it is analytic in the tilts and starts at order $t^2$.

\section{The square law}\label{sec:square}

\subsection{One probe}

Add the probe $P_a$ to $AE_S$. At $\beta=1$ and order $t^2$ the entropy changes by
\begin{equation}
\begin{aligned}
-\frac{t^2}2\int\nabla F_{f_a}\cdot\nabla W_S\,d\mu
&=\frac{t^2}2\int f_a(x)\lim_{z\to0}z^{-p}\partial_zW_S\,d^{p-1}x\\
&=t^2\,\frac{(p+1)N_p}2\iint\frac{f_a(x)V_S(x')}{|x-x'|^{2p}}\,d^{p-1}x\,d^{p-1}x' .
\end{aligned}
\label{eq:oneprobe}
\end{equation}
Near the sources $F_{f_a}=O(z^{p+1})$, so they give no boundary term. The kernel $|x-x'|^{-2p}$ agrees with the separated second shape variation of the entropy~\cite{FLP16}. For a profile $g$ supported away from $x=0$ define its amplitude
\begin{equation}
a[g]=\frac{(p+1)N_p}2\int\frac{g(x')}{|x'|^{2p}}\,d^{p-1}x' .
\label{eq:amp}
\end{equation}
For a unit-integral probe shrinking to $x=0$, the coefficient of $t^2$ in Eq.~\eqref{eq:oneprobe} tends to $a[V_S]$ as in Eq.~\Lone. The null tilt matters for an individual entropy difference. For $\beta_p<1$ the edge area density on the probe support changes by $\sqrt{1+(1-\beta_p^2)t^2|\nabla f_a|^2/4}-1$. To quadratic order in the width, the resulting leading ultraviolet term at radial cutoff $\ell$ is
\begin{equation*}
\frac{t^2(1-\beta_p^2)}{8(p-1)}\,\ell^{1-p}\int |\nabla f_a(x)|^2\,d^{p-1}x .
\end{equation*}
For $1-\beta_p=t^4$ this term is of order $t^6\ell^{1-p}$. It cancels locally in the two-probe combination of Sec.~\ref{sec:finite}.

We normalize the sources by $a[g_i]=1$. Then
\begin{equation}
a_S=a[V_S]=\sum_ih_i-\sum_{i\in S}b_i .
\label{eq:aS}
\end{equation}

\subsection{Two probes}

The combination $I(P_a{:}P_b\mid AE_S)$ contains the two one-probe areas with a plus sign and the zero- and two-probe areas with a minus sign. Terms linear in $U$ cancel. The last term of Eq.~\eqref{eq:deth} leaves the cross term of $|\nabla F_a+\nabla F_b|^2$, with $F_a=F_{f_a}$,
\begin{equation}
I(P_a{:}P_b\mid AE_S)=\frac{t^4}4\int(\nabla F_a\cdot\nabla F_b)\,|\nabla W_S|^2\,d\mu+O_\delta(t^6).
\label{eq:Qgrad}
\end{equation}
For a profile $g$ define
\begin{equation}
\sigma[g]=\tfrac12\Big(D^2F_g-\frac{\partial_zF_g}z\mathbf 1\Big),\qquad \sigma_S=\sigma[V_S].
\label{eq:sigma}
\end{equation}
It is trace-free because $\nabla^2F_g=p\,\partial_zF_g/z$. The identities $\mathcal L\,\partial_{x_i}F_g=0$ and $\mathcal L\,\partial_zF_g=-p\,\partial_zF_g/z^2$ give
\begin{equation}
\mathcal L(F_aF_b)=2\nabla F_a\cdot\nabla F_b,\qquad
\tfrac12\mathcal L|\nabla F_g|^2=|D^2F_g|^2-p\Big(\frac{\partial_zF_g}z\Big)^2=4|\sigma[g]|^2 .
\label{eq:Lid}
\end{equation}
Since $\mathcal L=z^p\nabla\cdot(z^{-p}\nabla\,\cdot\,)$ is symmetric for $d\mu$, moving it from $F_aF_b$ to $|\nabla W_S|^2$ gives
\begin{equation}
I(P_a{:}P_b\mid AE_S)=t^4\int F_aF_b\,|\sigma_S|^2\,d\mu+O_\delta(t^6),
\label{eq:Qs}
\end{equation}
which is Eq.~\LQ. The boundary flux is $z^{-p}(F_aF_b\,\partial_z|\nabla W_S|^2-|\nabla W_S|^2\,\partial_z(F_aF_b))$. Near a probe $F_aF_b=O(z^{p+1})$ and $|\nabla W_S|^2=O(z^{2p})$. Near a source $F_aF_b=O(z^{2p+2})$ and $|\nabla W_S|^2$ has bounded derivatives. The flux vanishes in both cases and at large $r$.

\subsection{Interpretation as shear}

Consider the cut $u=0$, $v=tW(y)$ with $W=W_S$. In $(u,v,y)$ coordinates put
\begin{equation}
k=\big(1,\tfrac{t^2}4|\nabla W|^2,\tfrac t2\nabla W\big),\qquad e_i=\partial_i+t\,\partial_iW\,\partial_v .
\end{equation}
The vector $k$ is null and orthogonal to every $e_i$. It generates the family of light rays that leaves the plane $u=0$, normalized by $k^u=1$ at the cut. The flat part of $z^2g(\nabla_{e_i}k,e_j)$ is $t\,\partial_i\partial_jW/2$, and the conformal factor contributes $-t\,\delta_{ij}\partial_zW/(2z)$. The optical matrix of the cut is thus $t\sigma_S$. Its trace, the expansion, vanishes. In empty AdS $R_{\mu\nu}k^\mu k^\nu=0$, so the Raychaudhuri equation gives $d\theta/ds=-t^2|\sigma_S|^2$ at the cut for an affine parameter $s$ with initial tangent $k$. Translation symmetry in $v$ conserves $z^{-2}du/ds$, so $du/ds=(z/z_{\rm cut})^2$. Thus $u$ itself is affine only along rays of constant $z$. The other family of rays stays in $u=0$ and does not enter.

\subsection{The coefficient}

The sources stay away from $x=0$. In a half ball $r<r_0$ around $y=0$ write $W_S=z^{p+1}M(y)$, where $M$ is smooth and $M(0)=2a_S/(p+1)$. Two horizontal derivatives of $W_S$ are $O(z^{p+1})$, and mixed derivatives are $O(z^p)$. The second vertical derivative is $p(p+1)z^{p-1}M+O(z^p)$, and $\partial_zW_S/z=(p+1)z^{p-1}M+O(z^p)$. Therefore
\begin{equation}
\sigma_S=z^{p-1}\big[a_S\,\mathsf D+O(r)\big],\qquad
\mathsf D=\mathrm{diag}(-1,\ldots,-1,p-1),\qquad |\mathsf D|^2=p(p-1),
\label{eq:near}
\end{equation}
uniformly in the direction of $y$. This is Eq.~\Lshear. The matrix $\mathsf D$ does not depend on the source.

Let the probes be unit-integral dilates, by the factor $\delta$, of fixed bumps with disjoint supports in the unit ball. For $2\delta<r<r_0$ one has $F_aF_b=N_p^2z^{2p+2}r^{-4p}[1+O(\delta/r)]$. The integrand of Eq.~\eqref{eq:Qs} becomes
\begin{equation}
N_p^2\,\big[p(p-1)\,a_S^2+O(r+\delta/r)\big]\,\omega_z^{3p}\,d\omega\,\frac{dr}r,\qquad\omega_z=\frac zr .
\label{eq:annulus}
\end{equation}
The errors integrate to $O(1)$. In the core $r<2\delta$ the probe fields are $O(\delta^{1-p})$, and the contribution is at most of order $\delta^{2-2p}\int_{r<2\delta}z^{p-2}\,d^py=O(1)$. For $r>r_0$ the integrand is at most a constant times $z^{p+2}r^{-4p}$, which is integrable for $p>1$. Hence
\begin{equation}
I(P_a{:}P_b\mid AE_S)=t^4\big[\Lambda_\delta\,a_S^2+O(1)\big]+O_\delta(t^6),\qquad \Lambda_\delta=\kappa_p\log(1/\delta),
\label{eq:law}
\end{equation}
which is Eq.~\Ltwo\ with Eq.~\Lkappa. The $O(1)$ is an absolute error. It is uniform for bounded coefficients $h_i,b_i$ at fixed profiles, also when $a_S=0$. The angular integral is elementary,
\begin{equation}
\kappa_p=N_p^2\,p(p-1)\,\frac{\pi^{(p-1)/2}\,\Gamma(\frac{3p+1}2)}{\Gamma(2p)},\qquad
\kappa_2=\tfrac5{2\pi},\ \ \kappa_3=\tfrac{24}{5\pi},\ \ \kappa_4=\tfrac{99}{4\pi^2}.
\label{eq:kappaclosed}
\end{equation}
The coefficient refers to probes of fixed shape that are dilated together. It is not uniform over all probes in $|x|<\delta$. For example, dilates by the factor $\delta^2$ also lie in this ball and give twice the logarithm.

\section{No finite factor}\label{sec:ratio}

\subsection{Two sources}

Take $b_E=b_O=1$, $h_E=h_O=\frac12$, and $1-\beta=t^4$. By Eq.~\eqref{eq:aS} the amplitudes for $S=\varnothing,E,O,EO$ are $1,0,0,-1$, and
\begin{equation}
\lim_{\delta\to0}\ \lim_{t\to0}\ \frac{(Q_\varnothing,Q_E,Q_O,R,Q_{EO})}{t^4\Lambda_\delta}=(1,0,0,0,1),
\label{eq:pattern}
\end{equation}
with $Q_{EO}=I(C{:}D\mid AEO)$. Here $R=O(t^6)$, because all four of its edges have $u=0$ at $\beta=1$ and no probe enters.

We also need that the denominator $Q_E+Q_O+R$ is positive. The profiles obey $V_O=-V_E=\frac12(g_E-g_O)\neq0$. By Eq.~\eqref{eq:Qs},
\begin{equation}
Q_E,\ Q_O=t^4\int F_CF_D\,|\sigma_O|^2\,d\mu+O_\delta(t^6).
\label{eq:lamdel}
\end{equation}
The probe fields are positive everywhere. If $\sigma_O$ vanished identically, then $D^2W_O=\phi\mathbf 1$, and commuting derivatives with a different index gives $\partial_i\phi=0$ for every $i$, since $p\ge2$. Decay would force $W_O=0$, contrary to its boundary value. So the integral is positive. Because $a[V_O]=0$, Eq.~\eqref{eq:near} gives $|\sigma_O|=O(r\,z^{p-1})$. The core of Eq.~\eqref{eq:lamdel} then costs $O(\delta^2)$, and the annulus is dominated by $r\,dr$. Away from $x=0$ the probe fields tend to the kernel of Eq.~\eqref{eq:F}. Hence the integral tends to the finite number $\lambda>0$ of Eq.~\Llambda, and
\begin{equation}
\lim_{t\to0}\frac{Q_\varnothing}{Q_E+Q_O+R}=\frac{\Lambda_\delta+O(1)}{2\lambda+o(1)}\qquad(\delta\to0).
\end{equation}
This is Eq.~\Lratio. The constant $\lambda$ depends on the sources. The growth is logarithmic in this order of limits.

\subsection{More sources and more terms}

Additional sources or additional correlations on the right side do not help. Take $m$ sources with $b_i=1$ and $h_i=d/m$ for an integer $1\le d<m$. Then $a_S=d-|S|$. The logarithm vanishes for \emph{every} $S$ with $|S|=d$, while $I(C{:}D\mid A)$ keeps the coefficient $d^2$. All source correlations $I(E_i{:}E_j\mid AE_S)$ are $O(t^6)$. So the ratio of $I(C{:}D\mid A)$ to the sum of all $I(C{:}D\mid AE_S)$ with $|S|=d$ and all these source correlations is unbounded.

\subsection{Order of the choices}

The parameters are chosen in the order sources, $\delta$, $t$, with $1-\beta=t^4$. No estimate has to be uniform in $\delta$. The error $O_\delta(t^6)$ in Eq.~\eqref{eq:law} is small only if $t$ is small compared with a power of $\delta$. For example, the quadratic area density $\frac12(|\nabla X|^2-|\nabla T|^2)$ contributes
\begin{equation}
\frac{t^2}4(1-\beta^2)\,B_{CD},\qquad
B_{ij}=-\int\nabla F_i\cdot\nabla F_j\,d\mu=(p+1)N_p\iint\frac{f_i(x)f_j(x')}{|x-x'|^{2p}}\,d^{p-1}x\,d^{p-1}x'>0 ,
\label{eq:quadratic}
\end{equation}
to every $I(C{:}D\mid AE_S)$, and $B_{CD}$ grows like $\delta^{-2p}$.

If instead $t\to0$ at fixed $\beta<1$, these terms dominate. Then $J=\frac{t^2}4(1-\beta^2)\big(B_{CD}+b_Eb_OB_{EO}\big)+O(t^4)>0$, and Eq.~\Lbound\ holds.

\section{A distant copy as sources}\label{sec:distant}

The second arrangement needs neither adjusted sources nor a rescaling of the probes. Take $h_i=b_i=1$, so that the sources lie to the left of the edge, with tilt $T=-\beta X$ opposite to that of the probes. Let $f_C,f_D$ be any two disjoint unit-integral bumps and let $g_E,g_O$ be their translates by $\mathcal Re_1$. Start from $AEO$, and let $\Delta_i$ denote the change of the entropy when a probe is added or a source is removed. Expanding Eq.~\eqref{eq:J10},
\begin{equation}
J=\big(\Delta_C\Delta_D\Delta_E\Delta_O-\Delta_C\Delta_D-\Delta_E\Delta_O\big)S .
\label{eq:Delta}
\end{equation}
At $\beta=1$ the last two terms involve a single null displacement and vanish. The first is the coefficient of the product of all four switches in Eq.~\eqref{eq:deth}. With $\mathcal K=\nabla F_C\cdot\nabla F_D$,
\begin{equation}
J=-\frac{t^4}2\int\mathcal K(y)\,\mathcal K(y-\mathcal Re_1)\,d\mu+O_{\mathcal R}(t^6).
\label{eq:KK}
\end{equation}
For $r=|y|$ large, both gradients in $\mathcal K$ tend to that of the kernel $P_0=N_pz^{p+1}r^{-2p}$, with relative error $O(1/r)$ uniformly in the direction, and
\begin{equation}
|\nabla P_0|^2=N_p^2\,z^{2p}r^{-4p}\big[(p+1)^2-4p\,\omega_z^2\big]\ \ge\ (p-1)^2N_p^2\,z^{2p}r^{-4p}.
\end{equation}
So $\mathcal K>0$ outside a fixed half ball of radius $r_0$. Inside the two exceptional half balls one factor is bounded and the other is $O(z^{2p}\mathcal R^{-4p})$. They contribute $O(\mathcal R^{-4p})$ in absolute value. For $r_0<r<\mathcal R/2$ the remote factor is $N_p^2z^{2p}\mathcal R^{-4p}[(p+1)^2+O(r/\mathcal R)]$, and the integrand is a function of the angle times $dr/r$. The other center gives the same. The rest is $O(\mathcal R^{-4p})$ by scaling. The two annuli cancel the factor $\frac12$, and
\begin{equation}
J=-t^4\mathcal R^{-4p}\big[c_p\log\mathcal R+O(1)\big]+O_{\mathcal R}(t^6),\qquad c_p=(p+1)^2N_p^2\,\kappa_p>0 .
\label{eq:distant}
\end{equation}
To evaluate $c_p$ using the angular integrals, note that replacing $\omega_z^{3p}$ by $\omega_z^{3p+2}$ multiplies Eq.~\eqref{eq:kappaclosed} by $(3p+1)/(4p)$, and $(p+1)^2-(3p+1)=p(p-1)$. Fix $\mathcal R$ large and then $t$ small, with $1-\beta=t^4$. Then $J<0$.

\section{Every positive value}\label{sec:values}

\subsection{Statement}

For $n\ge2$ probes and $m\ge2$ sources put
\begin{equation}
X_{ab}=I(P_a{:}P_b\mid A),\qquad Y_{ab,i}=I(P_a{:}P_b\mid AE_i),\qquad R_{ij}=I(E_i{:}E_j\mid A)\qquad(a<b,\ i<j).
\label{eq:vector}
\end{equation}
\emph{Every list of strictly positive numbers in Eq.~\eqref{eq:vector} is attained exactly in empty AdS$_{p+2}$, $p\ge2$, by regions with finitely many components on one smooth spacelike slice.} The slice depends on the list. The entropies in Eq.~\eqref{eq:vector} all belong to regions with one smooth edge. For $n=m=2$ this is Eq.~\Lvalues.

We do not claim that lists with a zero entry are attained. The closure of the set of attained lists contains all lists of nonnegative numbers. With strong subadditivity it contains nothing else. A constraint that defines a closed set, such as a weak inequality between continuous functions, and that holds for all regions of this kind therefore holds for all nonnegative lists.

\subsection{Two probes and two sources}

Let the target $(q_\varnothing,q_E,q_O,r_{EO})$ vary over a closed cube in the open positive orthant. Put
\begin{equation}
H=\sqrt{q_\varnothing},\qquad b_j=H+\sqrt{q_j},\qquad h_j=\frac{Hb_j}{b_E+b_O}\qquad(j=E,O).
\label{eq:choice}
\end{equation}
Then $0<h_j\le b_j$, and by Eq.~\eqref{eq:aS} the amplitudes are $a_\varnothing=H$ and $a_j=-\sqrt{q_j}$. Multiply each probe profile by $\Lambda_\delta^{-1/2}$. By Eq.~\eqref{eq:law} the three probe readings divided by $t^4$ equal $q_\varnothing,q_E,q_O$ up to $O(\Lambda_\delta^{-1})+O_\delta(t^2)$, uniformly on the cube.

Keep $1-\beta_p=t^4$ and choose
\begin{equation}
1-\beta_s^2=\frac{4t^2r_{EO}}{b_Eb_O\,B_{EO}} .
\end{equation}
Including a source moves its edge by $\frac t2b_jg_j$ in $X$ and by $-\beta_s$ times this in $T$. The quadratic area density then gives $R=\frac{t^2}4(1-\beta_s^2)b_Eb_OB_{EO}+O(t^6)=t^4r_{EO}+O(t^6)$, whatever the starting position of the edge. There is no further term of order $t^4$, because the source-only quartic term vanishes at $\beta_s=1$. In the probe readings the quadratic term does not depend on the sources, and the quartic coefficient changes by $O(t^2)$. So this tilt changes them only by $O_\delta(t^6)$.

All four readings divided by $t^4$ thus define a map $G$ of the cube into $\mathbb R^4$ that is close to the identity. It is continuous, because the edge data depend continuously on the target and the smooth combinations are analytic in the edge data.

\emph{Exactness.} Let the cube have center $v$ and radius $\rho$ in the maximum norm, and suppose $|G(w)-w|<\rho$ on it. The continuous map $w\mapsto v+w-G(w)$ takes the cube into itself. By Brouwer's theorem it has a fixed point, and there $G(w)=v$. First fix $\delta$ small, then $t$ small. This gives every reading $t^4v$ exactly, with connected lenses.

\subsection{Arbitrary size}

Use $N_{\mathrm{c}}$ translates of the same pattern on a line and take $t=N_{\mathrm{c}}^{-1/4}$. Then $N_{\mathrm{c}}t^4=1$ and $N_{\mathrm{c}}t^6=N_{\mathrm{c}}^{-1/2}$. The sum of the readings of $N_{\mathrm{c}}$ isolated patterns is the target up to $O(\Lambda_\delta^{-1})+O_\delta(N_{\mathrm{c}}^{-1/2})$. By Eq.~\eqref{eq:est} the threshold for the small graph does not depend on $N_{\mathrm{c}}$, so $N_{\mathrm{c}}$ may be taken as large as needed.

At finite spacing the readings are not exactly additive. They become so as the spacing grows at fixed $N_{\mathrm{c}}$, uniformly on the cube. Suppose not, and take a sequence of spacings and parameters that violates this. Pass to convergent parameters and recenter at one of the patterns. All other terms of $W$ tend to zero locally. By Eq.~\eqref{eq:est} and local compactness the graphs converge, together with their derivatives, to a small solution with the edge of that pattern alone. Uniqueness identifies it. Integrate the densities first over large disjoint hyperbolic balls around the patterns. The remainder is at most $c\,t^2N_{\mathrm{c}}$ times the tail of a single integral in Eq.~\eqref{eq:dens}, which is small for large balls. This contradicts the assumption.

Choose $\rho$ so that the cube around the target lies in the open orthant. Choose $\delta$ so that the first error is below $\rho/5$, then $N_{\mathrm{c}}$ so that the second is below $\rho/5$, then the spacing so that the third is below $\rho/5$. The true map is within $3\rho/5$ of the identity, and Brouwer's theorem gives the target exactly. All copies lie on one slice, because the supports of $\theta$ in Sec.~\ref{sec:slice} are disjoint with uniform bounds. The region $P_a$ is the union of its copies, and so is $E_i$.

\subsection{More probes and sources}

Use one pattern for each pair of probes. It contains only these two probes and all $m$ sources. With $H=\sqrt{X_{ab}}$, $b_i=H+\sqrt{Y_{ab,i}}$, and $h_i=Hb_i/\sum_jb_j$ it gives $t^4X_{ab}$ and $t^4Y_{ab,i}$ up to the errors above. Take both tilts equal to $1-t^4$, so that its source readings are $O_\delta(t^6)$. Use one more pattern for each pair of sources. It contains only these two sources, at $T=0$, with $h_i=b_i$ and widths $t^2(R_{ij}/B_{ij})^{1/2}g_i$ and $t^2(R_{ij}/B_{ij})^{1/2}g_j$. It gives $t^4R_{ij}+O(t^8)$. In isolation a pattern contributes nothing to a reading that involves a probe or source it does not contain. Repeat the finite list $N_{\mathrm{c}}=t^{-4}$ times and conclude as before.

\section{Selection of the HRT surface}\label{sec:unique}

We show that for small data the graph $\Phi$ is the only competing surface, in empty AdS and with or without a cutoff surface. Neither the topology nor the slope of a competitor $\Sigma$ is restricted. The argument does not assume that $\Sigma$ is achronal.

\subsection{Linear functions of the embedding}

Embed AdS as $Y\cdot Y=-1$ in flat space with two times. The mean curvature of $\Sigma$ in the ambient space is normal to the quadric, and
\begin{equation}
\Delta_\Sigma Y=p\,Y .
\label{eq:eigen}
\end{equation}
In Poincar\'e coordinates the linear functions are spanned by $1$, $x$, $q$, and $z^2+|x|^2+q^t\eta q$, each divided by $z$. Let $Y_{-1}=(1+z^2+|x|^2+q^t\eta q)/(2z)$ be the embedding time proportional to the cosine of global time.

\emph{Sign principle.} A linear function that is nonnegative on the rays of the edge, or on the edge itself if there is a cutoff surface, is nonnegative on $\Sigma$. To prove it add $\varepsilon Y_{-1}$ with $\varepsilon>0$. The edge, with its point at spatial infinity, is compact and lies near global time zero, so the sum tends to $+\infty$ at every end. A negative part would be compact in the interior. At a negative interior minimum Eq.~\eqref{eq:eigen} would give a negative Laplacian. Let $\varepsilon\to0$. Applying both signs shows that there are no closed components.

\emph{Patch.} Let $P_+=1/z$ and $Y_0=T/z$. On the edge $P_+\ge0$ and $|Y_0|\le c\,tP_+$. The sign principle extends these inequalities to $\Sigma$. If $P_+=0$ at a point, then $Y_0=0$ there, and the quadric equation reduces to a sum of squares equal to $-1$, which is impossible. So $\Sigma$ stays in the Poincar\'e patch and on the lift fixed by its edge.

\emph{Weak form.} For surfaces with interior singularities, test the weak form of an inequality for $\Delta_\Sigma$ with smooth approximations of the positive part above a positive level. Stationarity and locally integrable tangent traces make every term meaningful. A strictly positive Laplacian on a nonempty compact superlevel set contradicts the resulting gradient identity. No maximum at a regular point is needed. The same holds with a drift term $2\,d_\Sigma\log\varpi\cdot d_\Sigma$ after multiplication by $\varpi^2$, for smooth $\varpi>0$.

\subsection{Distance from the graph}

For fixed $x_0$ and $q_0$ put
\begin{equation}
\mathscr D=z^2-\ell^2+|x-x_0|^2+(q-q_0)^t\eta(q-q_0).
\label{eq:R}
\end{equation}
The function $\mathscr D/z$ is linear in $Y$, and so is any affine function of $q$ divided by $z$. A convex function of $q$ is the supremum of its affine supports. If it is bounded by $\mathscr D$ on the edge, the sign principle therefore extends the bound to $\Sigma$. Take $q_0=b(x_0)$. On the edge the slope of $b$ is $O(t)$, so $|q-q_0|^2\le c\,t^2\mathscr D$. Extend this to $\Sigma$ and then set $x_0=x$. The result is $(1-ct^2)|q-b(x)|^2\le c\,t^2(z^2-\ell^2)$. We measure the relative height in the Euclidean norm $|\zeta|^2=\zeta_X^2+\zeta_T^2$. By Eq.~\eqref{eq:est},
\begin{equation}
\zeta=\frac{q-\Phi(y)}z\quad\text{on }\Sigma\qquad\text{satisfies}\qquad|\zeta|\le c\,t .
\label{eq:zeta}
\end{equation}

\subsection{Comparison without a slope bound}

Write an orthonormal frame of $\Sigma$ as the columns of $z(\mathsf M,\mathsf N)$ in the coordinates $(y,q)$, so that $\mathsf M^t\mathsf M+\mathsf N^t\eta\mathsf N=\mathbf 1$. For a function $g(y)$ one has $(\Delta_\Sigma-p)(g/z)=z\,\mathsf M\mathsf M^t\!:\!D^2g-p\,\partial_zg$. The first-derivative terms are fixed by testing $g=1,x_i,z$. Since $(\Delta_\Sigma-p)(q/z)=0$, Eq.~\eqref{eq:E} gives
\begin{equation}
(\Delta_\Sigma-p)\zeta=z\,(h^{-1}-\mathsf M\mathsf M^t)\!:\!D^2\Phi .
\label{eq:zetaeq}
\end{equation}
Let $\mathsf K=\mathsf N-D\Phi\,\mathsf M=d_\Sigma\zeta+\zeta\otimes d_\Sigma\log z$ measure the difference of the slopes. The frame condition gives $|\mathsf M|^2\le p+|\mathsf N|^2\le p+2|D\Phi|^2|\mathsf M|^2+2|\mathsf K|^2$, hence $|\mathsf M|\le c(1+|\mathsf K|)$. Since $|d_\Sigma\log z|\le|\mathsf M|$ and $|\zeta|$ is small, $|\mathsf K|\le c(|d_\Sigma\zeta|+|\zeta|)$. Expanding the frame condition once more,
\begin{equation}
\mathsf M^th\,\mathsf M-\mathbf 1=-\mathsf M^tD\Phi^t\eta\mathsf K-\mathsf K^t\eta D\Phi\,\mathsf M-\mathsf K^t\eta\mathsf K .
\end{equation}
The matrices $\mathsf M^th\mathsf M-\mathbf 1$ and $h^{1/2}\mathsf M\mathsf M^th^{1/2}-\mathbf 1$ have the same norm, even if $\mathsf M$ is singular. So $|\mathsf M\mathsf M^t-h^{-1}|\le c(t|\mathsf K|+|\mathsf K|^2)$. With Eq.~\eqref{eq:est} and Eq.~\eqref{eq:zeta},
\begin{equation}
\tfrac12\Delta_\Sigma|\zeta|^2\ \ge\ |d_\Sigma\zeta|^2+p|\zeta|^2-c\,t|\zeta|\big(t|\mathsf K|+|\mathsf K|^2\big)\ \ge\ \tfrac34\,p\,|\zeta|^2
\label{eq:main}
\end{equation}
for small $t$. Large slopes of $\Sigma$ are allowed, because the term $|d_\Sigma\zeta|^2$ absorbs them.

If $|\zeta|^2-\varepsilon Y_{-1}$ were positive somewhere for some $\varepsilon>0$, it would have a positive maximum away from the edge. There Eq.~\eqref{eq:eigen} and Eq.~\eqref{eq:main} give a positive Laplacian, a contradiction. Let $\varepsilon\to0$ to get $\zeta=0$. So $\Sigma$ is contained in the graph.

\emph{It covers the graph once.} Write the area measure of $\Sigma$ as $\vartheta\,dA$ on the graph, with $\vartheta=0$ off $\Sigma$. Stationarity under tangential variations gives $\int\vartheta\,\mathrm{div}\,\mathsf V\,dA=0$ for every compactly supported tangent field $\mathsf V$. So $\vartheta$ is constant on the connected graph. The unit boundary condition forces $\vartheta\ge1$, and the graph itself attains $\vartheta=1$. All constants in this section depend on the slopes in Eq.~\eqref{eq:est} and not on the number of copies in Sec.~\ref{sec:values}.

\subsection{Homology}

Let $0<\bar\beta<1$ bound the slope of the boundary slice, and let $(x_0,X_0,T_0)$ be a point on it. On the edge $|T-T_0|^2\le\bar\beta^2(|x-x_0|^2+(X-X_0)^2)$. This is the same as $(\bar\beta^{-2}-1)(T-T_0)^2\le\mathscr D$ there. As above this extends to the graph,
\begin{equation}
|T-T_0|^2\le\bar\beta^2\big(|x-x_0|^2+(X-X_0)^2+z^2-\ell^2\big).
\end{equation}
For $\ell=0$ this is a joint Lipschitz bound for the times on the graph and on the boundary slice. The graph itself has slope $O(t)$.

For $\ell>0$ we need the squared vertical distance $(z-\ell)^2$ instead of $z^2-\ell^2$. Fix a collar height $a_0$. For $z\ge a_0$ the ratio of the two is at most $(a_0+\ell)/(a_0-\ell)$, which is close to one for small $\ell$. For $\ell\le z\le a_0$, Eq.~\eqref{eq:est} and $\nu>1$ give $|\partial_z\Phi|\le c\,tz$, with a constant that may depend on the fixed array. Comparing first with the cutoff-surface point directly below, the joint slope in the collar is at most $(\bar\beta^2+c^2t^2a_0^2)^{1/2}$. Choose $a_0$ so that this is below one, and then $\ell$ small. The choice depends on the tilt.

In both cases the prescribed times have a common Lipschitz constant $\bar\beta'<1$. They extend to all points $P$ of the half space by $\inf_Q[T(Q)+\bar\beta'|P-Q|]$, clamped to the range of the prescribed times. The result is an achronal slice that contains the graph and the boundary slice. On it the side $X<\Phi_X(y)$ has the required boundary. This is the homology region. The graph is therefore the HRT surface for every sufficiently small $t$ and all tilts below one. This completes the proof of Eq.~\Lratio, Eq.~\Lvalues, and the violation of Eq.~\Lbound.

\section{The facets}\label{sec:facets}

\subsection{Five parties}

Use Table I of Ref.~\cite{HC19}. For orbit 5 keep the printed labels. For orbit 8 send $ABCDEO$ to $CEODAB$. Throughout we write each inequality without the purifier $B$, by replacing terms that contain $B$ with their complements. It is then a statement about the remaining regions, in a pure or mixed state. With $M=\{C,D,E,O\}$ the slacks, larger side minus smaller side, are
\begin{equation}
\mathcal F_5=J+\sum_{i\in M}S_{M\setminus i}-S_{M}-S_{CE}-S_{CO}-S_{DE}-S_{DO},\qquad
\mathcal F_8=J+S_{CD}+S_{EO}-\sum_{i\in M}S_i .
\label{eq:facets}
\end{equation}
In terms of correlations,
\begin{equation}
\begin{aligned}
\mathcal F_8&=J-I(C{:}D)-I(E{:}O),\\
\mathcal F_5&=J-I(C{:}D)+I(E{:}O\mid CD)-I(E{:}O\mid C)-I(E{:}O\mid D).
\end{aligned}
\label{eq:corr}
\end{equation}
Orbit 8 fails whenever $J<0$ and the two mutual informations are nonnegative. Conversely, orbit 8 and subadditivity imply $J\ge0$. So Eq.~\Lbound\ is implied by facets, but it is not itself one. For orbit 5 the term $I(E{:}O\mid CD)$ has the opposite sign, and more input is needed. The correction to $J$ vanishes if the entropies of the four lenses add, $S_K=\sum_{j\in K}S_j$ for every $K\subseteq M$, because each $S_j$ then has total coefficient $3-1-2=0$.

\subsection{The toric family}

Let $m=2k+1$ and $n=2l+1$ with $k,l\ge1$. The $(m,n)$ toric inequality~\cite{CSWZ24,CLY24} for two cyclic lists $A_1,\ldots,A_m$ and $B_1,\ldots,B_n$ that together are pure reads
\begin{equation}
\sum_{i=1}^m\sum_{j=1}^nS_{A_i^+B_j^-}\ \ge\ \sum_{i=1}^m\sum_{j=1}^nS_{A_i^-B_j^-}+S_{A_1\cdots A_m} ,
\label{eq:toric}
\end{equation}
where $A_i^\pm$ consists of $(m\pm1)/2$ consecutive entries starting at $i$, and $B_j^-$ of $(n-1)/2$. We assign the first list to $A,E_1,\ldots,E_{2k}$ and the second to $B,P_1,\ldots,P_{2l}$, in any order.

For sets $\mathcal U$ of sources and $\mathcal V$ of probes define
\begin{equation}
\mathcal S(\mathcal U,\mathcal V)=S_{AE_{[2k]\setminus\mathcal U}P_{\mathcal V}},\qquad
G(\mathcal U,\mathcal V)=S_{E_{\mathcal U}P_{\mathcal V}} .
\end{equation}
Number the sources along the cyclic list starting after $A$, and the probes starting after $B$. For a function $f$ of subsets of $\{1,\ldots,2k\}$ let $e(f)=f(\varnothing)$, let $\mu_k(f)$ be the sum of $f$ over the $k+1$ intervals of length $k$ minus the sum over the $k$ intervals of length $k+1$, and let $\nu_k=\mu_k-e$. Then
\begin{equation}
\nu_kf=\sum_{1\le j\le i\le k}\big(f_{Ki}+f_{Kj'}-f_K-f_{Kij'}\big),\qquad j'=k+j,\quad K=\{i+1,\ldots,k+j-1\},
\label{eq:interval}
\end{equation}
which is Eq.~\Linterval. To prove it fix $j$ and let $d_i$ be the change of $f$ when $k+j$ is adjoined to the interval from $i$ to $k+j-1$. The summand is $d_{i+1}-d_i$. Its sum over $i=j,\ldots,k$ is $d_{k+1}-d_j$, and the sum over $j$ telescopes. In particular $\nu_k$ annihilates constants and functions of a single element. On the product of two bits it gives $-1$ for the $\binom{k+1}2$ pairs in $\mathcal P_k=\{(i,k+j):1\le j\le i\le k\}$ and zero for the others.

Sort the windows in Eq.~\eqref{eq:toric} by whether they contain $A$ and $B$, and replace terms with $B$ by their complements. Windows with $A$ and without $B$ remove $k$ sources (sign $+$) or $k+1$ sources (sign $-$) and add $l$ probes. Windows with $B$ and without $A$ give, after complementation, the same with $l+1$ probes and opposite signs. The other two classes give $G$ with all signs reversed. The slack is therefore
\begin{equation}
\mathcal T=(\mu_k\otimes\mu_l)(\mathcal S-G)-\mathcal S(\varnothing,\varnothing).
\end{equation}
If lens entropies add, $G$ is a sum of functions of single elements, and $(\mu_k\otimes\mu_l)G=0$. Then
\begin{equation}
\mathcal T=(\nu_k\otimes e+e\otimes\nu_l+\nu_k\otimes\nu_l)\mathcal S .
\label{eq:Tsmooth}
\end{equation}
This is a smooth combination. For $k=l=1$ it is $J$.

Take $h_i=b_i=1$ and all tilts $1-t^4$, so that $V_S=\sum_{i\in\mathcal U}g_i$. At null tilt the first two terms of Eq.~\eqref{eq:Tsmooth} involve a single null displacement and vanish. In the last term the cross terms of $-\frac18|\nabla U|^2|\nabla W|^2$ give a factor $-\frac12$ for each pair of sources and pair of probes, and the two functionals give $(-1)^2$. The polarized form of Eq.~\eqref{eq:Qs} is
\begin{equation}
\int(\nabla F_a\cdot\nabla F_b)(\nabla F_{g_i}\cdot\nabla F_{g_j})\,d\mu=4\int F_aF_b\,\sigma[g_i]\!:\!\sigma[g_j]\,d\mu .
\end{equation}
With Eq.~\eqref{eq:near} and unit amplitudes,
\begin{equation}
\begin{aligned}
\mathcal T&=-2t^4\!\!\sum_{(i,j)\in\mathcal P_k}\ \sum_{(a,b)\in\mathcal P_l}\int F_aF_b\,\sigma[g_i]\!:\!\sigma[g_j]\,d\mu+O_\delta(t^6)\\
&=-2t^4\binom{k+1}2\binom{l+1}2\big[\Lambda_\delta+O(1)\big]+O_\delta(t^6).
\end{aligned}
\label{eq:Tval}
\end{equation}
This is Eq.~\Ltoric. The mixed product $\sigma[g_i]\!:\!\sigma[g_j]$ need not be positive everywhere, but its logarithm has a positive coefficient because both amplitudes are one. For fixed $k,l$ there are finitely many orderings of the two lists. One choice of $\delta$ and then $t$ gives $\mathcal T<0$ for all of them. The construction requires $k,l\ge1$. It does not address the members with $m=1$ or $n=1$.

\section{Isolated lenses in empty AdS}\label{sec:wall}

Isolated lenses have cusps at their rims, so we specify the regulator. All edges are placed on one radial cutoff surface $z=\ell>0$ with the boundary coordinates of Eq.~\eqref{eq:lens}. The entropies are those of the class defined at the beginning, for surfaces that end on the cutoff surface only at the prescribed edge. We show that at every sufficiently small $\ell$ the entropies of unions of lenses add exactly. By Sec.~\ref{sec:finite} the slacks then tend to the values computed above as $\ell\to0$. This is a statement about the limit of the slacks with a common cutoff surface. We did not show that every regulator for the individual cusped regions gives the same value. The violation of Eq.~\Lbound\ does not depend on this point.

\subsection{No surface connects two lenses}

Take all centers on a line, with coordinate $s=x_1$. In units of the largest support radius let the centers be at least $100$ apart, and let all widths and $\ell$ be below one half. Let $\Sigma$ end on a union of cutoff-surface lenses, and put $\mathsf W=(x_2,\ldots,x_{p-1},X,T)$. Comparison with affine functions of $\mathsf W$ gives $|\mathsf W|\le2$ on $\Sigma$. Write orthonormal tangent columns as $z(\mathsf A,\mathsf Z,\mathsf W')$ in the coordinates $(s,z,\mathsf W)$. On the kernel of $\mathsf A$, which has dimension at least $p-1$, the frame condition gives $|\mathsf Z\mathsf v|^2+|\mathsf W'\mathsf v|^2\ge|\mathsf v|^2$. So $\mathsf k=|\mathsf Z|^2+|\mathsf W'|^2\ge p-1$. From Eq.~\eqref{eq:eigen}, for $H=z^2+3|\mathsf W|^2$,
\begin{equation}
\frac{\Delta_\Sigma H}{2z^2}=3\mathsf k-p+\frac6z\,\mathsf Z\cdot\mathsf W'^{\,t}\,\mathsf W\ \ge\ \Big(3-\frac6z\Big)\mathsf k-p .
\end{equation}
On the rims $H\le13$. Where $H>48$ one has $z>6$, and the right side is larger than $2(p-1)-p\ge0$. By the maximum principle $H\le48$ on $\Sigma$. Let $s=s_0$ be the midpoint of a gap between neighboring centers. On the rims $z^2+(s-s_0)^2+\sum_{i\ge2}x_i^2+X^2-T^2\ge49^2$, and the sign principle extends this to $\Sigma$. At $s=s_0$ the left side is at most $48+4$. So $\Sigma$ does not reach $s=s_0$.

The probes are much closer to each other than to the sources. First treat the probe cluster as one group, of radius below one in units of the largest support radius, and separate it from the sources and the sources from each other. Then repeat the argument inside the cluster in units of the probe radius. This requires that the undilated probe profiles have centers at least $100$ support radii apart, and that $t$ and $\ell$ are small in both units. These numbers are convenient, not optimal.

\subsection{Additivity}

\emph{Lower bound.} Cut $\Sigma$ in the empty gaps. Each piece $\Sigma_j$ ends exactly on the rim of one lens. The homology region also splits. On the achronal slice that contains $\Sigma$, the section $s=s_0$ is a connected graph over $(x_2,\ldots,x_{p-1},X,z)$ with $z\ge\ell$. It does not meet $\Sigma$, and it meets the cutoff surface outside the lenses. So the region is empty along it. Restricting the region to the slab around one lens and leaving it empty elsewhere on the same slice bounds $\Sigma_j$ alone with unit multiplicity. Hence $\Sigma_j$ competes for the lens $j$ by itself. The linear functions $(T\mp\beta X)/z$ vanish on its rim, so $\Sigma_j$ lies in the boosted plane $T=\pm\beta X$, whose metric is hyperbolic. Affine bounds confine its horizontal projection to the convex hull of the lens, hence the surface lies in the cylinder over that hull. Let $\mathcal A_j$ be the least area in this plane among fillings of the rim. Then the area of $\Sigma$ is at least $\sum_j\mathcal A_j$.

\emph{Upper bound.} At $\ell>0$ the cutoff-surface lens is a filling of finite area, even where its two faces are tangent. Nearest-point projection onto the hyperbolic convex hull of the rim does not increase area. The hull is compact, lies in $z\ge\ell$, and touches the cutoff surface only on the rim. Compactness for integral currents~\cite{FF60} gives a minimizer among all fillings. It is stationary in spacetime because the boosted plane is totally geodesic. Cone the difference of the cutoff-surface lens and the minimizer inside the convex cylinder. This gives an integer-valued function of bounded variation. Truncating it to $[0,1]$ keeps the trace on the cutoff surface and does not increase the area, so we may take the minimizer to bound a region. The cylinders are disjoint. The regions fit together on the slice $T=T_b(x,X)$, extended independently of $z$, because $T_b$ agrees with the boosted planes there if the linear range of $\chi$ covers the hulls. Their union is an admissible surface of area $\sum_j\mathcal A_j$.

So lens entropies add on the cutoff surface. For all sufficiently small $\ell$ one has $\mathcal F_5=\mathcal F_8=J$ and the reduction in Eq.~\eqref{eq:Tsmooth}. All these slacks are negative in the limit $\ell\to0$. This holds for every order of the two lists in Sec.~\ref{sec:facets}. For orbit 8 it is enough that the two mutual informations are nonnegative.

\section{A patch of another boundary}\label{sec:patch}

\subsection{Hypotheses and statement}

Consider an asymptotically AdS$_{p+2}$ spacetime, $p\ge2$, and a point of its boundary. We assume the following.
\begin{itemize}
\item[(i)] The conformal completion is globally hyperbolic with timelike boundary. The point has a causally convex chart with timelike time lines and a spacelike Cauchy surface that is tangent to $T=0$ and normal to the boundary at the point.
\item[(ii)] In this chart, with $\bm x=(x,X)\in\mathbb R^p$,
\begin{equation}
g=L^2z^{-2}\bar g,\qquad\bar g=dz^2+g_{\mu\nu}(z,\bm x,T)\,dx^\mu dx^\nu,
\label{eq:FG}
\end{equation}
with $g_{\mu\nu}dx^\mu dx^\nu=d\bm x^2-dT^2$ at the point, and with $g_{\mu\nu}$ of class $C^{2,\alpha}$ up to $z=0$ for some $0<\alpha<1$, smooth inside, and with smooth boundary data.
\item[(iii)] Competing surfaces are achronal to the boundary slice. This is part of the homology condition stated at the beginning.
\end{itemize}
No field equation, no energy condition, and no condition on the first normal derivative of $g_{\mu\nu}$ is used. In a larger class of extremal surfaces property (iii) would be an additional causal assumption. It does not follow from (ii). In empty AdS the selection argument did not use it.

\emph{Take a finite set of regions with smooth edges as in Secs.~\ref{sec:ratio}--\ref{sec:facets}, or a compact family of such sets, at strict tilts. Let $t$ be small enough that the scaled derivatives in Eq.~\eqref{eq:est} and the slopes of the edges lie below a fixed threshold depending only on $p$. Dilate it by $\varrho\to0$ into the chart. Then for small $\varrho$ the HRT surface of every smooth region is a small graph. All smooth combinations converge to their values in empty AdS, uniformly on the family.} The same holds with a common cutoff surface that is removed at the end, as specified below.

\emph{Consequences.} Strict inequalities survive for small $\varrho$. So Eq.~\Lbound\ fails in every small patch, with any prescribed finite factor on the right side. The exact statement in Eq.~\Lvalues\ also survives. In Sec.~\ref{sec:values} the map to the readings is within $3/5$ of the radius of the cube from the identity. The transfer changes it by less than another fifth on the whole cube, and Brouwer's theorem applies again. The smallness condition on $t$ does not interfere, because $N_{\mathrm{c}}=t^{-4}$ may be increased before the spacing is fixed. If the two mutual informations in Eq.~\eqref{eq:corr} are nonnegative, orbit 8 fails too.

The proof has five steps. We first make the experiment compact. We then exclude surfaces that leave a neighborhood of it. Inside this neighborhood we find the perturbed graph and show that nothing else competes. Then we check the homology condition and the limit.

\subsection{Compact form}

Dilate the vacuum experiment into a small neighborhood of the origin. This is an isometry of AdS. It makes the displacement $\Phi$ small but does not change $D\Phi$ or $z D^2\Phi$. These are small by the condition on $t$. Then apply the isometry
\begin{equation}
(\bm x',z',T')=(e_X,0,0)+\frac{2(\bm x-e_X,z,T)}{\Theta},\qquad \Theta=|\bm x-e_X|^2+z^2-T^2 ,
\label{eq:inversion}
\end{equation}
which satisfies $|\bm x'|^2+z'^2-T'^2-1=4X/\Theta$. The plane $X=T=0$ becomes the unit hemisphere, and the left side becomes its inside. Drop the primes and put
\begin{equation}
r^2=|\bm x|^2+z^2,\qquad s=\log r,\qquad\omega=(\bm x,z)/r,\qquad w=\omega_z,\qquad q=(s,T).
\end{equation}
Each vacuum surface becomes a graph $q=F_0(\omega)$ over the open hemisphere, with
\begin{equation}
|F_0|+|DF_0|+w|D^2F_0|\quad\text{small, including scaled H\"older norms.}
\label{eq:F0}
\end{equation}
Indeed, in the old coordinates $\Theta\asymp1+|y|^2=:\mathsf d^2$, $w\asymp z/\mathsf d^2$, and the inversion changes the tangent by $O(|D\Phi|+|\Phi|/\mathsf d)$ relative to that of the plane. One more derivative times $z$ costs $O(z|D^2\Phi|)$. The projection to $\omega$ is a proper local diffeomorphism, hence one to one. For a fixed family the second derivatives are bounded near the rim and $\partial_wF_0=O(w)$, because the local expansion starts at second order. At the image of infinity $F_0/w$ vanishes like $w^\nu$ by Eq.~\eqref{eq:est}. A smooth change of the cutoff function has no effect on smooth combinations, as in Sec.~\ref{sec:finite}.

\emph{Common cutoff surface.} In this compact chart use $w=z/r=\ell$ in a band around all the rims, including both faces of each lens. Keep $r$, the direction $\bm x/|\bm x|$, and the boundary time fixed when transporting the partition to the cutoff surface. Elsewhere extend the defining function as a smooth positive multiple of $z$. This gives one cutoff surface for all terms. In the original planar coordinates of Sec.~\ref{sec:wall} the cutoff surface was $z=\ell$. In the compact chart the cutoff height near the rims is instead $z=\ell r$.

\subsection{An empty annulus}

We choose the boundary slice so that it contains extra points in an annulus around the experiment. Let $\epsilon_0>0$ be small and fixed. At the points at distance $\rho=\epsilon_0r$ from the center in the directions $\pm e_1,\pm e_2$ of $\mathbb R^p$ prescribe
\begin{equation}
T_b(\pm\rho e_1)=+\epsilon_0\rho,\qquad T_b(\pm\rho e_2)=-\epsilon_0\rho ,
\label{eq:witness}
\end{equation}
for all $r$ in a range $r_1\le r\le e^{\Gamma}r_1$. Use disjoint angular caps times $\epsilon_0|\bm x|$, tapered at the ends, with slope below $\frac13$. Start so far out that the smallest of these $\rho$ lies outside the experiment. Take a point of $\Sigma$ at $(\bm x,z,T)$ with $|\bm x|^2+z^2=r^2$. One of the two early points $\pm\rho e_2$ has nonnegative scalar product with $\bm x$, so its spatial distance is at most $r\sqrt{1+\epsilon_0^2}$. Achronality with it and with the corresponding late point gives, in the flat metric $\bar g$,
\begin{equation}
|T|/r\ \le\ \sqrt{1+\epsilon_0^2}-\epsilon_0^2<1 .
\end{equation}
The strict bound $|T|/r\le c<1$ persists for small errors of $\bar g$ and for small cutoff heights $\ell>0$, straightening the cutoff surface first when $\ell>0$. For the same reason $\Sigma$ cannot leave the box through its early or late faces. All ratios, including $\Gamma$, are fixed before $\varrho\to0$.

Rescale to $r_1=1$. For a stationary surface and a function $f$ let
\begin{equation}
\mathscr L f=\Delta_\Sigma f-2\,d_\Sigma\log z\cdot d_\Sigma f=z^2\sum_j\bar\nabla^2f(\mathsf e_j,\mathsf e_j)-p\,z\,\partial_zf ,
\label{eq:conf}
\end{equation}
where $\mathsf e_j$ is a tangent frame that is orthonormal for $\bar g$. This follows from the conformal change of the connection. Let $\mathsf T_j=dT(\mathsf e_j)$, $\mathsf R_j=dr(\mathsf e_j)$, $v=T/r$, and $\varsigma=\sqrt{1-v^2}$. In flat space
\begin{equation}
\mathscr Lr=\frac{z^2}r\big(|\mathsf T|^2-|\mathsf R|^2\big),\qquad
\mathscr L\sqrt{r^2-T^2}=-\frac{z^2}{r\varsigma^3}|\mathsf R-v\mathsf T|^2,\qquad |\mathsf R|^2\le1+|\mathsf T|^2 .
\end{equation}
Let $C(\log r)$ be smooth with $0\le C\le2$, zero near both ends and equal to $2$ on a middle band. Put $f=rC-\sqrt{r^2-T^2}=ra$, so $a=C-\varsigma$. If $\bar g$ differs from the flat metric by $\epsilon$ in $C^1$, then
\begin{equation}
\begin{aligned}
\frac r{z^2}\mathscr Lf&=a\big(|\mathsf T|^2-|\mathsf R|^2\big)+\mathsf Q+C'|\mathsf T|^2+C''|\mathsf R|^2+O(\epsilon)(1+|\mathsf T|^2),\\
\mathsf Q&=\varsigma\big(|\mathsf T|^2-|\mathsf R|^2\big)+\varsigma^{-3}|\mathsf R-v\mathsf T|^2\ \ge\ \frac{\varsigma^3}{1+\varsigma^2}\,|\mathsf T|^2 .
\end{aligned}
\label{eq:band}
\end{equation}
The lower bound holds because the quadratic form $\mathsf Q$ has determinant $v^2$ and the coefficient of $|\mathsf R|^2$ is $\varsigma^{-3}-\varsigma$. It controls arbitrarily large boosts of $\Sigma$.

Now put $H=f/z_+$ with $z_+=z+\frac1{10}$. The quotient rule replaces $\mathscr Lf$ by $\mathscr Lf-H\mathscr Lz$, up to a drift term, and $\mathscr Lz=-pz$ in flat space. In the units of Eq.~\eqref{eq:band} this adds $p\,r^2a/(zz_+)$. Where $H>\frac12$ one has $a>z_+/(2r)$, and the sum of this term and the possible loss $-a$ is at least
\begin{equation}
\Big(\frac{p\,r^2}{z\,z_+}-1\Big)a\ \ge\ \frac12\Big(\frac{p\,r}z-\frac{z_+}r\Big)\ \ge\ \frac12\Big(p-\frac{11}{10}\Big)>0 .
\end{equation}
Choose $\Gamma$ so large that the terms with $C'$ and $C''$ are small compared with this surplus and with the lower bound of $\mathsf Q$. Then choose $\epsilon$ small. The operator $\mathscr L$ with the extra drift is strictly positive on $H$ wherever $H>\frac12$. Near the ends of the annulus $H<0$, and $\Sigma$ has no edge in the annulus. By the maximum principle $H\le\frac12$. But where $C=2$ one has $a\ge1$ and $H\ge r/z_+>\frac12$. So $\Sigma$ does not meet the middle band. It splits there, and the part inside has exactly the edge of the experiment. Parts outside have no edge and cannot lower the area.

\subsection{Continuation inside}

Write the metric as $w^{-2}\tilde g$. In empty AdS $\tilde g_0=d\Omega_p^2+ds^2-e^{-2s}dT^2$, where $d\Omega_p^2$ is the metric of the unit hemisphere. Use Eq.~\eqref{eq:conf} with $w,\tilde g$ in place of $z,\bar g$. A graph $q=F(\omega)$ is extremal if $-\mathscr L(q-F)/w$, evaluated on its tangent planes, vanishes. At $F=0$ the linearization in empty AdS is $w\Delta_\Omega F-p\nabla w\cdot\nabla F$. On $F=wV$ it is the operator $\mathcal M$ of Eq.~\eqref{eq:weight} for the hyperbolic metric $w^{-2}d\Omega_p^2$, because $\Delta_\Omega w=-pw$ and $|\nabla w|^2=1-w^2$. As in Sec.~\ref{sec:graphs}, it has bounded inverses on every weight $w^b$, $0\le b\le\nu$, uniformly in the cutoff height $\ell$ for $w=\ell$. For uniqueness at weight zero compare with small multiples of $w^{-c}$, $0<c<1$. At small graphs the linearized operator differs from $\mathcal M$ by $O(\epsilon)$ plus the small norm in Eq.~\eqref{eq:F0}, also after averaging over a segment of graphs. The residual at $F_0$ tends to zero with $\epsilon$. On a cutoff surface one first corrects $F_0$ in $\ell\le w\le2\ell$ to match the edge, which costs $O(\ell)$ after division by $w$. Contraction gives a unique nearby extremal graph $F$, continuous in the parameters, with
\begin{equation}
\|(F-F_0)/w\|_{2,\alpha}\to0\qquad(\varrho,\ell\to0).
\label{eq:cont}
\end{equation}

\subsection{Nothing else inside}

We exclude a competitor that is folded or boosted. In flat space $T$, $\mathsf B=r^2-T^2-1$, and $D_*=|\bm x-\bm x_0|^2+z^2-(T-T_0)^2$ satisfy $\mathscr L(\cdot)=0$. Put $q'=(T,\mathsf B)$, let the subscript $0$ denote any point of the rim, and let $\xi$ bound the $C^1$ distance of the rim from the unit sphere. Then on $\Sigma$
\begin{equation}
|q'-q_0'|^2\le c\,\xi^2D_*+c_0\,\epsilon z^2 .
\label{eq:pinch}
\end{equation}
This holds on the rim. Applying $\mathscr L$ to the left side minus the right gives a nonnegative result. The square contributes $2z^2|\mathsf T|^2$, the last term contributes at least $2c_0\epsilon z^2(p-1-|\mathsf T|^2)$, and the metric errors are $O(\epsilon z^2)(1+|\mathsf T|^2)$. Choose $c_0$ large and then $\epsilon$ small, using $p>1$. The maximum principle gives Eq.~\eqref{eq:pinch}. Comparing with the rim point in the same horizontal direction, one finds that $\mathsf e=q-F(\omega)$ satisfies $|\mathsf e|\le c\,\gamma w$ on $\Sigma$. Here $\gamma$ bounds $\xi+\sqrt\epsilon$ and the norm of the small graph.

Write a $\tilde g$-orthonormal frame as $(\mathsf P,\mathsf Q')$ in the coordinates $(\omega,q)$, and $\mathsf N=\mathsf Q'-DF\,\mathsf P$. As in Sec.~\ref{sec:unique}, $|\mathsf P|\le c(1+|\mathsf N|)$ and $|\mathsf P\mathsf P^t-h^{-1}|\le c(|\mathsf e|+|\mathsf N|+|\mathsf N|^2)$. Subtracting the equation of the graph gives
\begin{equation}
|\mathscr L\mathsf e|\le c\,w\big(\gamma|\mathsf e|+\gamma|\mathsf N|+|\mathsf N|^2\big),\qquad
\mathscr Lw\le-pw+c\,\gamma w+c\,w^2\big(|\mathsf N|+|\mathsf N|^2\big).
\end{equation}
In the first bound, $w|D^2F|\le\gamma$ multiplies the difference of the frames, and the remaining connection terms contain two slopes, a slope and $\mathsf N$, or two factors of $\mathsf N$. Since $|d_\Sigma\mathsf e|^2=w^2|\mathsf N|^2$, it follows that $\mathscr L|\mathsf e|^2\ge w^2|\mathsf N|^2-c\gamma|\mathsf e|^2$. Suppose $\mathsf m=\sup|\mathsf e|^2/w>0$. Then $\mathsf m=O(\gamma^2)$. The set where $|\mathsf e|^2>\mathsf mw/2$ is nonempty and stays away from the rim, where the ratio vanishes. On it
\begin{equation}
\mathscr L\big(|\mathsf e|^2-\tfrac12\mathsf mw\big)\ \ge\ (1-c\mathsf m)w^2|\mathsf N|^2-c\,\mathsf m\,w^2|\mathsf N|+\mathsf m\,w\big(\tfrac p2-c\gamma\big)>0 ,
\end{equation}
because absorbing the middle term costs only $O(\mathsf m^2w^2)$. This contradicts the maximum principle. So $\mathsf e=0$, and $\Sigma$ covers the graph once by the argument at the end of Sec.~\ref{sec:unique}.

\subsection{Homology and the limit}\label{sec:collar}

For a boundary point $(\bm x_*,T_*)$ on a slice of slope $\bar\beta<1$ the vacuum surface satisfies
\begin{equation}
(T-T_*)^2\le\bar\beta^2\big(|\bm x-\bm x_*|^2+z^2\big),
\end{equation}
because $\mathscr L$ of the left side minus the right side is $2(1-\bar\beta^2)z^2|\mathsf T|^2\ge0$. This strict margin persists for the perturbed surface. Away from the rim use compactness. Near the rim compare first with the rim point in the same direction. The horizontal and time derivatives inward are $O(w)+o(1)$ for a fixed family, while the vertical derivative is bounded below. At a finite cutoff height $\ell>0$, the corresponding rim point lies at $w=\ell$. The cutoff surface has spatial slope $O(\ell)$ for the fixed family. After straightening it, the time difference is at most $(\bar\beta+o(1))$ times the horizontal distance plus a small multiple of the vertical distance from the cutoff surface. Choose the collar and then the errors, including $\ell$, small enough that the sum of the squares of these two coefficients is below one. Cauchy--Schwarz gives the required joint slope bound. The common Lipschitz extension of Sec.~\ref{sec:unique} gives an achronal graph through the surface and the boundary slice. It can be joined to the original Cauchy surface at the edge of the box, where that surface is nearly flat after the dilation. A compact strict replacement in a causally convex chart is again a Cauchy surface. The spatial disk bounds the required side.

Finally, compare two perturbed surfaces whose edges agree near some rim point. Their difference divided by $w$ solves a linear equation with zero data there. Localizing with a cutoff gains a power of $w$ at each step, up to the weight $w^\nu$. So the surfaces differ by $O(w^{1+\nu})$ and their slopes by $O(w^\nu)$. The densities relative to $d\Omega_p$ differ by $O(w^{\nu-p})=O(w^{-1/2})$, which is integrable, uniformly on the family. In a smooth combination the terms pair up locally in this way, since at each rim point only one region can move the edge. With Eq.~\eqref{eq:cont} this gives the uniform convergence of all smooth combinations, and the same limit with a cutoff surface.

\section{Isolated lenses in a patch}\label{sec:isolated}

Orbit 5 and the other toric inequalities contain entropies of unions of lenses without $A$. In a patch we do not prove that these add. Either of the following assumptions is sufficient. With either one, Eq.~\eqref{eq:Tsmooth} holds up to terms that vanish at classical order, and by Sec.~\ref{sec:patch} all toric inequalities with $m,n\ge3$ fail in the patch. In both cases take the support radii so small compared with the separations that a copy of the annulus of Sec.~\ref{sec:patch}, with its four extra points, fits around each lens. The edge of $A$ is close to the unit sphere in $\bm x$. Choose the axes of the extra points at $45^\circ$ to its normal, so that the extra points do not lie on it. This works for $p\ge2$.

\subsection{First assumption: correlations}

\emph{Regulated mutual information for separated regions is nonnegative and cannot increase when either region is reduced. For regions with smooth edges its classical limit agrees with HRT.} On the same slice enclose each lens $K_i$ and the support of its local time interpolation in a ball $D_i$ with a smooth rim at time zero. Choose the balls disjoint and their rims inside the inner boundaries of the corresponding empty bands. The extra points used for the annuli lie outside the balls. By the empty annulus the HRT surface of a union of these balls splits, so the entropies of the balls add at classical order. For $K=\bigcup_iK_i$,
\begin{equation}
0\le\sum_iS_{K_i}-S_K=\sum_{i>1}I\Big(K_i:\bigcup_{j<i}K_j\Big)\le\sum_{i>1}I\Big(D_i:\bigcup_{j<i}D_j\Big),
\end{equation}
and the right side vanishes at classical order. No statement about an individual cusp is needed. This argument is also an alternative to Sec.~\ref{sec:wall} in empty AdS.

\subsection{Second assumption: fillings on a cutoff surface}

\emph{For each single lens and all sufficiently small cutoff heights there is a filling of finite area in the class defined at the beginning.} We then use infima of areas. Attainment is not needed.

\emph{Lower bound.} The empty annuli isolate the part of $\Sigma$ on each rim. On the achronal slice through $\Sigma$, the part of a gap inside the slice is a connected half annulus without $\Sigma$. The homology region is constant there and is fixed by the cutoff surface. Keep the part inside the annulus and leave the region empty outside. In the outer part of the annulus deform the slice to the boundary times without $\Sigma$, by taking minima and maxima with spacelike graphs $\pm\mathsf h(r)$ that start above the bound for $|T|$, dominate the prescribed times at the extra points, and taper to zero with slope below $\frac13$. Such minima and maxima of achronal graphs are achronal. In the neighborhoods of all other lenses use an extension of the \emph{prescribed} boundary times that contains no part of $\Sigma$. Taking $\epsilon_0$ small leaves room for this taper in the outer part of the annulus. The result competes for the single lens with the full boundary slice. So the area of $\Sigma$ is at least the sum of the separate infima.

\emph{Upper bound.} Take nearly minimal fillings of the single lenses, deform their slices in the same way in disjoint annuli, and join them. The total area approaches the sum of the infima. Hence $S_K=\sum_iS_{K_i}$ at each small cutoff height.

\section{Strong subadditivity is a separate input}\label{sec:ssa}

The attained lists of Sec.~\ref{sec:values} are nonnegative by strong subadditivity. For a general metric this property does not follow from the hypotheses of Sec.~\ref{sec:patch}. To see this, take two disjoint nonnegative probe bumps with fields $F_1,F_2$, and change the metric of empty AdS in a compact interior set to
\begin{equation}
g_\tau=z^{-2}\big[(1+\tau\chi(y,u,v)u^2)\,dy^2-du\,dv\big],\qquad\tau>0 ,
\end{equation}
where $\chi\ge0$ is smooth with compact support, does not depend on $u,v$ near the plane $u=v=0$, and is nonzero there. Light cones become narrower, so the spacetime remains globally hyperbolic. The metric and its first derivatives on the plane are unchanged.

At null tilt the four surfaces in $I(P_1{:}P_2\mid A)$ have $v=0$ and $u=tF$ with $F=0,F_1,F_2,F_1+F_2$ at $\tau=0$. By stationarity the first variation of their areas in $\tau$ comes only from the explicit change of the metric, which is half the trace of the change of the induced metric. The cutoff flux vanishes as in Sec.~\ref{sec:patch}. Therefore
\begin{equation}
\partial_\tau I(P_1{:}P_2\mid A)\Big|_{\tau=0,\,\beta=1}=\frac p2t^2\int\chi\,\big[F_1^2+F_2^2-(F_1+F_2)^2\big]d\mu=-p\,t^2\int\chi\,F_1F_2\,d\mu<0 .
\end{equation}
The small extremal graphs depend smoothly on $(t,\beta,\tau)$, since the metric perturbation is smooth and supported away from the boundary. The mixed difference starts at $t^2$. Its coefficient vanishes at $\tau=0$, $\beta=1$ and has strictly negative $\tau$ derivative there. Fix a sufficiently small $\tau>0$, then fix $\beta<1$ close enough to one that the coefficient remains negative. Finally take $t>0$ small.

The plane at $t=0$ remains exactly extremal for this fixed $\tau$. In the compact chart it is the time-zero disk. The graphs converge to this disk in $C^1$ as $t\to0$. At the chosen fixed tilt the disk has a strict joint slope margin with the boundary data. The perturbation can shift the graph by order $\tau t$. Indeed the quadratic density contains $-\nabla u\cdot\nabla v/2+p\tau\chi u^2/2$, so the linearized equation for $v$ is $\mathcal L v=-2p\tau\chi u$. This displacement tends to zero at fixed $\tau$. The collar argument in Sec.~\ref{sec:collar} preserves that margin for small $t$, and the perturbation only narrows the light cones. One can place the extra points of the annulus outside the compact perturbation. The selection argument of Sec.~\ref{sec:patch}, with its assumption (iii), therefore applies, and the conditional mutual information is negative on a strictly spacelike slice. This requires no bound on $\tau$ relative to $1-\beta$. On the plane $R_{uu}=-p\,\tau\chi<0$, so the example violates the null convergence hypothesis of the strong subadditivity theorems~\cite{HHM13,Wall14}.

\section{Numerical checks in $\mathrm{AdS}_4$}\label{sec:num}

The proof does not use the results of this section. They test the normalization, the logarithm, the signs, and the nonlinear equations. They follow the graphs of Sec.~\ref{sec:graphs}. They do not test the selection of the HRT surface or the transfer to a patch.

\subsection{Order $t^4$}

Here $p=2$ and $N_2=2/\pi$. Put $\varpi=x+iz$. From Eq.~\eqref{eq:F}, $\partial_\varpi^2$ of the kernel with source $x'$ is $-(3/\pi)z(\varpi-x')^{-4}$, and $\sigma\!:\!\sigma'=2\operatorname{Re}(\partial_\varpi^2W\,\overline{\partial_\varpi^2W'})$. We evaluated Eq.~\eqref{eq:Qs} and Eq.~\eqref{eq:oneprobe} by Gauss--Legendre quadrature in $\log r$ and the polar angle. All profiles are multiples of $\exp[-1/(1-\tau^2)]$ on $|\tau|<1$. The probes have unit integral, radius $\delta/4$, and centers $\pm\delta/2$. The sources have radius $1/4$, unit amplitude, $b_j=1$, and $h_j=\frac12$. A quadrature sum over a profile is a sum of point sources. Points closer to a support than a few node spacings were therefore left out, where the true integrand is negligible.

\begin{table}[h]
\caption{Readings at $\beta=1$ divided by $t^4$. ``Response'' is the response of probe $C$ in Eq.~\eqref{eq:oneprobe} for $S=\varnothing$ divided by $t^2$, with limit $1$. ``Slope'' is the increase of $Q_\varnothing/t^4$ per unit of $\log(1/\delta)$ from the previous row, divided by $\kappa_2$. In all rows $Q_O=Q_E$, $Q_{EO}=Q_\varnothing$, and $R=0$.}
\begin{ruledtabular}
\begin{tabular}{lccccc}
$\delta$ & response & $Q_\varnothing/t^4$ & $Q_E/t^4$ & $Q_\varnothing/(Q_E+Q_O)$ & slope\\ \hline
\multicolumn{6}{l}{sources centered at $1$ and $1.6$}\\
$0.3$ & 0.6290 & 1.14391 & 0.82030 & 0.697 & \\
$0.1$ & 0.8490 & 1.90176 & 0.82156 & 1.157 & 0.8669\\
$10^{-2}$ & 0.9833 & 3.70678 & 0.82614 & 2.243 & 0.9851\\
$10^{-3}$ & 0.9983 & 5.53857 & 0.82628 & 3.351 & 0.9997\\
$10^{-4}$ & 0.9998 & 7.37090 & 0.82629 & 4.460 & 1.0000\\
$10^{-6}$ & 1.0000 & 11.03558 & 0.82629 & 6.678 & 1.0000\\ \hline
\multicolumn{6}{l}{sources centered at $-1$ and $1$}\\
$0.1$ & 1.0294 & 1.18102 & 1.16510 & 0.507 & \\
$10^{-2}$ & 1.0003 & 2.85643 & 1.29089 & 1.106 & 0.9144\\
$10^{-4}$ & 1.0000 & 6.51687 & 1.29455 & 2.517 & 0.9988\\
$10^{-6}$ & 1.0000 & 10.18154 & 1.29455 & 3.932 & 1.0000
\end{tabular}
\end{ruledtabular}
\label{tab:linear}
\end{table}

The slopes in Table~\ref{tab:linear} approach one, consistent with $\kappa_2=5/(2\pi)$. The entries $Q_E/t^4$ converge to $\lambda$. For large probe separations the ratio is below one and Eq.~\Lbound\ holds. The first geometry is the one in Fig.~1(d).

\subsection{Nonlinear surfaces}

We solved the full equations for all 16 combinations of the four regions, for sources centered at $1$ and $1.6$. We used biquadratic finite elements on graded grids and a quasi-Newton iteration with the linearized operator until the relative change in each field was below $10^{-13}$. We retained $\epsilon=1-\beta$ as an independent input. If $X_p$ and $X_s$ are the probe and source contributions to $X$, we imposed $u=(2-\epsilon)X_p+\epsilon X_s$ and $v=-\epsilon X_p-(2-\epsilon)X_s$. This retains the small null components even when $1-\epsilon$ rounds to one in double precision. We made no expansion in $t$.

\begin{table}[h]
\caption{Nonlinear readings for the first geometry of Table~\ref{tab:linear}. The formula rows give the order-$t^4$ predictions at $\beta=1$. All nonlinear rows use mesh 6, with 54\,735 nodes at $\delta=0.1$ and 77\,161 at $\delta=0.01$. The five columns from $Q_\varnothing$ to $J$ are in units of $t^4$. We compute $J=Q_E+Q_O+R-Q_\varnothing$ and the ratio $Q_\varnothing/(Q_E+Q_O+R)$ before rounding.}
\begin{ruledtabular}
\begin{tabular}{llccccccc}
$\delta$ & $t$ & $1-\beta$ & $Q_\varnothing$ & $Q_E$ & $Q_O$ & $R$ & $J$ & ratio\\ \hline
$0.1$ & formula & $0$ & 1.90176 & 0.82156 & 0.82156 & $0$ & $-0.25865$ & 1.157\\
$0.1$ & $10^{-3}$ & $0$ & 1.90044 & 0.82117 & 0.82117 & $0$ & $-0.25809$ & 1.157\\
$0.1$ & $10^{-3}$ & $10^{-12}$ & 1.91227 & 0.83300 & 0.83300 & $9.527\times10^{-5}$ & $-0.24617$ & 1.148\\ \hline
$0.01$ & formula & $0$ & 3.70678 & 0.82614 & 0.82614 & $0$ & $-2.05449$ & 2.243\\
$0.01$ & $10^{-4}$ & $0$ & 3.70390 & 0.82575 & 0.82575 & $0$ & $-2.05241$ & 2.243\\
$0.01$ & $10^{-4}$ & $10^{-20}$ & 3.70402 & 0.82587 & 0.82587 & $9.527\times10^{-11}$ & $-2.05229$ & 2.243
\end{tabular}
\end{ruledtabular}
\label{tab:nonlinear}
\end{table}

Table~\ref{tab:nonlinear} compares null and spacelike tilts on the same grid at each $\delta$. At null tilt the three numerical probe readings agree with the formula to within $0.1\%$. At $\delta=0.1$, setting $1-\beta=t^4$ raises each probe reading in units of $t^4$ by about $0.0118$, as predicted by Eq.~\eqref{eq:quadratic}. At $\delta=0.01$ the quadratic coefficient is larger by a factor of $10^4$. We use $1-\beta=10^{-20}$, giving a shift of about $0.000118$. Both spacelike rows have negative slack. Keeping $1-\beta=t^4$ requires widths small compared with $\delta^p$ to suppress the quadratic contribution.

We also ran mesh 4, with 26\,535 and 36\,645 nodes, respectively. For the spacelike rows, the absolute difference between meshes divided by the absolute mesh 6 value is below $0.22\%$ for the three probe readings, $J$, and the ratio, and below $0.30\%$ for $R$. At $\delta=0.01$ the differences for $J$ and $R$ are $0.215\%$ and $0.283\%$, respectively. These comparisons measure grid sensitivity.

\subsection{Distant copy}

For the arrangement of Sec.~\ref{sec:distant} we used probe profiles proportional to $(1-\tau^2)^4$ with radius $1$ and centers $\pm1.5$. Quadrature of Eq.~\eqref{eq:KK} gives $\mathcal R^8J/t^4=0.371$ at $\mathcal R=6$, $-0.414$ at $8$, $-1.515$ at $12$, and $-8.798$ at $160$. The bound holds at the first separation and fails at the others. From $\mathcal R=160$ to $320$ the value decreases by $2.007$, compared with $c_2\log2=2.012$ from Eq.~\eqref{eq:distant}, where $c_2=90/\pi^3$.

\subsection{Algebra}

The map of Sec.~\ref{sec:static} was enumerated on all 32 inputs, and the star graphs were tested with exact arithmetic on 500 random lists. The bound for stabilizer states was tested on 60\,000 random states of 6 to 12 qubits. The expansions in Eq.~\eqref{eq:J10} and Eq.~\eqref{eq:corr} were compared with the printed rows of Ref.~\cite{HC19}. The identity in Eq.~\eqref{eq:interval} was checked for $k\le6$ with random functions, and Eq.~\eqref{eq:Tsmooth} with the coefficient in Eq.~\eqref{eq:Tval} for $k,l\le4$ from the literal sum in Eq.~\eqref{eq:toric}. The identities in Eq.~\eqref{eq:Lid} for the kernel were verified symbolically for $p=2,\ldots,5$, and the angular integral in Eq.~\eqref{eq:kappaclosed} for $p=2,3,4$. The calculations use Python, NumPy, SciPy, and SymPy. The Letter describes the use of AI tools.